\documentclass[aps,twocolumn,pra,tightenlines,superscriptaddress,10pt]{revtex4-2}
\usepackage{amssymb}
\usepackage{natbib}
\usepackage{amsmath}
\usepackage{graphicx}
\usepackage{subfigure}
\usepackage[utf8]{inputenc}
\usepackage{txfonts}
\usepackage{booktabs}
\usepackage{color}
\usepackage{url}
\usepackage{amsfonts}
\usepackage[utf8]{inputenc}
\usepackage[colorlinks=true,urlcolor=blue,linkcolor=blue,citecolor=blue]{hyperref}

\usepackage{physics}
\usepackage{siunitx}
\usepackage{mleftright}

\newcommand{\secref}[1]{\mbox{Section~\ref{#1}}}

\newcommand{\appref}[1]{\mbox{Appendix~\ref{#1}}}
\renewcommand{\eqref}[1]{\mbox{Eq.~(\ref{#1})}}

\newcommand{\figpanel}[2]{Fig.~\hyperref[#1]{\ref*{#1}(#2)}}
\newcommand{\figpanels}[3]{Fig.~\hyperref[#1]{\ref*{#1}(#2)--(#3)}}
\newcommand{\figpanelNoPrefix}[2]{\hyperref[#1]{\ref*{#1}(#2)}}

\begin{document}
\title{Nonreciprocal correlations in two-photon scattering from a giant-atom system}

\author{Guoqing Cai}
\affiliation{Center for Theoretical Physics, School of Physics and Optoelectronic Engineering, Hainan University, Haikou 570228, China}

\author{Ruolin Chai}
\affiliation{Center for Theoretical Physics, School of Physics and Optoelectronic Engineering, Hainan University, Haikou 570228, China}

\author{Lei Du}
\affiliation{Department of Microtechnology and Nanoscience (MC2), Chalmers University of Technology, Gothenburg 41296, Sweden}

\author{Anton Frisk Kockum}
\affiliation{Department of Microtechnology and Nanoscience (MC2), Chalmers University of Technology, Gothenburg 41296, Sweden}

\author{Yong Li}
\email{yongli@hainanu.edu.cn}
\affiliation{Center for Theoretical Physics, School of Physics and Optoelectronic Engineering, Hainan University, Haikou 570228, China}

\date{\today}


\begin{abstract}

We study two-photon scattering from both two-level and $\Lambda$-type three-level giant atoms, each coupled to a one-dimensional waveguide at two spatially separated points through the transition between its ground and excited states. For single-photon scattering, it is known that a phase difference between the coupling coefficients at the two coupling points, combined with dissipation to another environment than the waveguide, can lead to nonreciprocal transmission already for a two-level system; a drive on the other transition in a $\Lambda$ system can further tune this nonreciprocity.
Here, we find that, for two-photon scattering, nonreciprocity is possible without other loss channels than the waveguide, even for a two-level system. Although the total two-photon transmission is reciprocal in this case, the transmitted photons exhibit strongly \emph{direction-dependent correlations}. The mechanism giving rise to these nonreciprocal correlations is that, under an appropriate phase-matching condition, the transmitted two-photon wave function contains an interaction-induced bound-state contribution for one incidence direction, whereas the photons propagate independently for the opposite direction. The photon-photon correlations, including their strength and spatial extent, can therefore be controlled by tuning the phase difference between the coupling strengths at the two coupling points. We furthermore show that adding a coherent drive field on the other transition in the $\Lambda$ system provides additional control of the two-photon scattering and correlations. Our results demonstrate a flexible mechanism for realizing direction-dependent few-photon correlations in giant-atom systems, which can be implemented in superconducting circuits and may find applications in quantum information processing and directional transport of correlated photons.

\end{abstract}

\maketitle


\section{Introduction}

Controlling light-matter interactions and directing photon propagation are central goals in quantum optics~\cite{cohen2024atom, kimble2008quantum, gonzalez2024light, cirac1997quantum}, enabling the manipulation of photonic quantum states and controlled transfer of quantum information between distant nodes. Over the past two decades, waveguide quantum electrodynamics (QED) has emerged as a promising platform for achieving these goals, particularly in systems based on one-dimensional (1D) waveguides~\cite{sheremet2023waveguide, roy2017colloquium, Gu2017, liao2016photon, fayard2021many, cai2026collective}. By confining light in the transverse directions and guiding its propagation along a single spatial dimension, these structures enable efficient coupling between quantum emitters and guided photons~\cite{astafiev2010resonance}.

Within the platform of waveguide QED, various approaches have been developed to realize directionality in photon emission and absorption. One representative approach is to engineer chiral light--matter interaction~\cite{lodahl2017chiral, suarez2025chiral}. In such systems, atoms couple with unequal strengths to the left- and right-propagating waveguide modes~\cite{pichler2015quantum}, enabling direction-dependent photon emission and photon transport~\cite{ramos2016non, gonzalez2016nonreciprocal, xu2017nonreciprocal, cheng2017controllable, yan2018targeted, wang2019phase}. Such chiral coupling provides a natural route to cascaded quantum systems, in which one quantum emitter can influence another without reciprocal backaction~\cite{carmichael1993quantum, gardiner1993driving, stannigel2012driven, Combes2017}. In nanophotonic waveguides, chiral coupling can be achieved through spin–momentum locking, where the local polarization of light depends on its propagation direction, allowing selective coupling to polarization-dependent transitions of quantum emitters~\cite{lodahl2017chiral, sollner2015deterministic}. This approach relies on engineering asymmetric coupling strengths to the two propagation directions, which can impose constraints on the physical implementation and tunability of the system. This challenge motivates the exploration of alternative mechanisms that exploit quantum interference to control the directionality in photon transport.

One promising avenue for making more use of interference effects in waveguide QED is offered by giant atoms (GAs), artificial quantum emitters that have been experimentally realized in superconducting quantum circuits~\cite{Gustafsson2014, Manenti2017, Satzinger2018, andersson2019non, kannan2020waveguide, vadiraj2021engineering, joshi2023resonance, Hu2024, Jouanny2025, almanakly2026driven, Yang2026} and extensively studied in recent years~\cite{kockum2021quantum, frisk2014designing, guo2017giant, gonzalez2019engineering, guo2020oscillating, carollo2020mechanism, zhao2020single, wang2021tunable, JiaGA2021, du2021nonreciprocal, du2021Lambda, soro2022chiral, Zhao2022Lambda, du2022giantd, wang2022chiral, du2022giant, chen2022nonreciprocal, liu2022tunable, soro2023interaction, LimOscillating, du2023complex, zhang2023quantum, Du2023QST, yin2023generation, xu2024catch, Wang2024, du2025dressed, chen2025simulating, Leonforte2025, sun2025non, DiBenedetto2025, Diekmann2026, song2026single, yue2026correlation, Wang2026, Rieck2026}. Unlike conventional small atoms, which couple to an electromagnetic field at a single point, a GA couples to the field at multiple spatially separated points, where the separation can be on the order of wavelengths or more. Such a multi-point coupling geometry gives rise to self-interference between different coupling paths, providing additional flexibility for engineering light--matter interactions. This flexibility enables a variety of interesting quantum phenomena, including frequency-dependent relaxation rates and Lamb shifts~\cite{frisk2014designing}, non-exponential atomic decay~\cite{andersson2019non, guo2017giant, du2022giantd, du2022giant}, and exotic photon--atom bound states~\cite{zhao2020single, guo2020oscillating, LimOscillating}. In particular, studies have shown that a GA can exhibit chiral light--matter interaction by engineering the coupling-phase difference between its different coupling points, enabling nonreciprocal single-photon scattering under suitable conditions~\cite{chai2025single, chen2022nonreciprocal, cai2023frequency, zhou2023chiral, Wang2024}. In superconducting circuits, such phases can be engineered using flux-tunable Josephson-junction loops at the coupling points~\cite{wang2022chiral} or a tunable-coupler circuit, as has been demonstrated in recent experiments~\cite{joshi2023resonance, Yang2026}.

Despite these advances, most studies of phase-controlled scattering in GA systems have focused on the single-photon regime~\cite{chai2025single, chen2022nonreciprocal,JiaGA2021, du2021Lambda, zhao2020single, cai2023frequency, zhou2023chiral}. In comparison, the few-photon regime remains less 
explored~\cite{gu2023correlated, gu2024two, gao2024harnessing, xue2026two}, particularly regarding how the phase difference between local coupling points affects two-photon scattering.
Recently, Gao \textit{et al}.~\cite{gao2024harnessing} studied the spontaneous emission of correlated photon pairs from a ladder-type three-level GA prepared in its uppermost state and coupled to a 1D waveguide at multiple points. The results showed that optimizing the strength and phase of the GA–waveguide coupling at each point can suppress single-photon emission and enable directional emission of correlated photon pairs. In addition, Yue \textit{et al}.~\cite{yue2026correlation} investigated photon correlations in the scattering of weak coherent pulses by a GA.
They showed that photon bunching and antibunching are strongly influenced by the ratio of the incident-pulse width to the atomic lifetime. Furthermore, the propagation phase accumulated between coupling points was shown to provide additional control over the photon statistics. These findings motivate a closer examination of how the coupling phases of a GA affect two-photon scattering.

Building on these developments, we theoretically investigate two-photon scattering in an effective GA coupled to a 1D waveguide at two spatially separated points, with equal coupling magnitudes but different coupling phases. We consider two cases: one with a two-level GA and the other with a $\Lambda$-type three-level GA. In both cases, the waveguide couples to the transition between the ground and excited states. For the $\Lambda$-type GA, an external field coherently drives the transition between the metastable and excited states. For these systems, we first briefly revisit the single-photon scattering properties and then extend the analysis to the two-photon regime. Using the Lippmann--Schwinger (LS) formalism~\cite{zheng2013persistent}, we obtain analytical expressions for the interacting two-photon scattering wave functions. We analyse these expressions with a focus on how the coupling phase difference controls the directional asymmetry of the two-photon correlations, as well as how the external coherent drive further modifies these correlations in the three-level case.

We consider two-photon scattering with both photons incident from the same side of the waveguide. Under an appropriate phase-matching condition, we find that the transmitted two-photon wave functions become direction-dependent. For incidence from one side, the transmitted wave function contains both a coherent scattering contribution and an interaction-induced two-photon bound-state contribution, whereas for incidence from the opposite side, the GA becomes transparent and the photons propagate independently. Under this phase-matching condition, both photons are transmitted with unit probability for either incidence direction when there is no loss outside the waveguide. The spatial correlations of the transmitted photons, however, depend strongly on the incidence direction. We refer to this behavior as \emph{nonreciprocal correlations} in the scattering. The phase difference between the couplings turns out to provide an effective means of controlling both the strength and the spatial extent of these correlations, leading to tunable bunching and antibunching and, in particular, a strong enhancement of the zero-separation coincidence probability relative to the symmetric-coupling case. 

We further find that the external coherent drive in the three-level case provides an additional control knob for reshaping the two-photon correlations (through the resulting dressed-state structure and interference) and can extend their spatial correlation length. Thus, these GA setups, which can be implemented using superconducting circuits, demonstrate great flexibility and tunability for shaping two-photon scattering and correlations, with potential applications in transfer of quantum information in quantum networks.

The rest of this article is structured as follows. In \secref{sea}, we present a theoretical model of our setup with its Hamiltonians for the different cases, including how these cases can be realized in superconducting circuits. In \secref{sec-one}, we review single-photon scattering for a $\Lambda$-type three-level GA. Then, in \secref{sec-two}, we derive expressions for two-photon scattering in the two-level case and study how they are affected by the phase difference between couplings; in \secref{sec-ex}, we add a third level and an external coherent drive to the picture and study the effect of this driving. We conclude in \secref{sec-dis}, including a discussion of the experimental feasibility and potential future applications of our proposed setup. Finally, we include three appendices with more detailed derivations of results that are used in the main text.


\section{Model and Hamiltonian}
\label{sea}

\begin{figure}
	\centering
	\includegraphics[width=\linewidth]{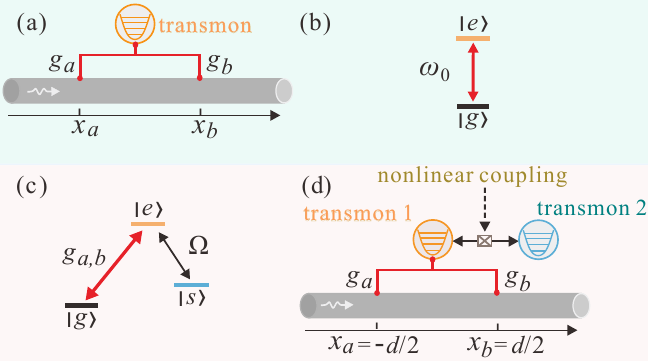}
	\caption{(a) Schematic of a GA side-coupled to a 1D waveguide. 
    (b) Level structure of a two-level GA, where $\ket{g}$ and $\ket{e}$ are the ground and excited states, respectively. 
    (c) Level structure of a $\Lambda$-type three-level GA, with the ground state $\ket{g}$, excited state $\ket{e}$, and metastable state $\ket{s}$. The $\ket{g} \leftrightarrow \ket{e}$ transition couples to the waveguide through the two coupling points, while the $\ket{s} \leftrightarrow \ket{e}$ transition is driven by a coherent field with driving strength $\Omega$. 
    (d) Schematic of a giant transmon molecule side-coupled to a 1D waveguide at two spatially separated coupling points $x_a$ and $x_b$, with complex coupling strengths $g_a$ and $g_b$. The giant transmon molecule consists of two nonlinearly coupled transmons, labeled transmon 1 and transmon 2, with transmon 1 coupled to the waveguide at both coupling points.}
	\label{fig1}
\end{figure}

In waveguide QED, GAs interact with propagating fields through multiple spatially separated coupling points along a waveguide, as illustrated in \figpanel{fig1}{a}, where $x_a$ and $x_b$ are the coordinates of two coupling points. The effects of self-interference arising from multiple coupling points on photon scattering can be seen already for the simplest model of a two-level GA, consisting of a ground state $\ket{g}$ and an excited state $\ket{e}$ with transition frequency $\omega_0$, as illustrated in \figpanel{fig1}{b}. The free Hamiltonian of the two-level GA is ($\hbar=1$ throughout this article) 
\begin{equation}
H_{\text{q},2} = \omega_0 \ketbra{e}{e} .
\end{equation}
This is the first model we study in this article.

Moreover, the introduction of an additional metastable state $\ket{s}$ with energy $\omega_s$ and a coherent drive extends the two-level GA to a $\Lambda$-type three-level GA, as shown in \figpanel{fig1}{c}, providing an additional degree of control over photon scattering. The $\ket{g} \leftrightarrow \ket{e}$ transition remains coupled to the waveguide, while the $\ket{s} \leftrightarrow \ket{e}$ transition is driven by the coherent field with frequency $\omega_d$ and driving strength $\Omega$. In a frame rotating at $\omega_d$ [using the transformation $U_\text{rot} = \exp \mleft( i \omega_d t \ketbra{s}{s} \mright)$] and under the rotating-wave approximation, the resulting Hamiltonian is
\begin{equation}
H_{\text{q}, \Lambda} = \omega_0 \ketbra{e}{e} + (\omega_0 - \Delta_c) \ketbra{s}{s} + \frac{\Omega}{2}(\ketbra{s}{e} + \ketbra{e}{s}) ,
\end{equation}
with $\Delta_c = \omega_0 - \omega_s - \omega_d$ the detuning between the $\ket{s} \leftrightarrow \ket{e}$ transition frequency $\omega_0 - \omega_s$ and the coherent field. This is the second model we study in this article.

Experimentally, GAs can be implemented using transmon qubits~\cite{Koch2007} in superconducting circuits. In theoretical studies, GAs are often described using two- or three-level models, as we discussed above. In fact, a transmon qubit is inherently a quantum system with an anharmonic multi-level ladder structure~\cite{blais2021circuit}. In this article, for convenience of calculations in the two- and three-level cases (as explained further below) and to connect more clearly to experiment, we base our calculations on a configuration in which two coupled transmons interact through one of them with a 1D waveguide at two separated coupling points $x_a=-d/2$ and $x_b=d/2$, as shown in \figpanel{fig1}{d}. However, we emphasize that there are simpler experimental setups possible for most of the effects we find in this article. Hereafter, we refer to our setup as a ``giant transmon molecule'', reflecting the bipartite structure of the system and the nonlocal nature of the system--field interaction. The complex coupling strengths at the two coupling points are denoted as $g_a=g\exp(-i\theta/2)$ and $g_b=g\exp(i\theta/2)$, where $g$ is real and the coupling phase difference $\theta$ is introduced by a Josephson-junction loop threaded by external fluxes~\cite{joshi2023resonance}. 

The Hamiltonian describing our model is given by~\cite{fang2016photon}
\begin{align}
	H &= H_{\mathrm{q}} + H_{\mathrm{w}} + H_{\mathrm{int}} + V, \label{h1} \\
	H_{\mathrm{q}} &= \mleft( \omega_0 - i \gamma_e/2 \mright) b^\dag_e b_e + \mleft( \omega_0 - \Delta_c \mright) b^\dag_s b_s + \frac{\Omega}{2} \mleft( b^\dag_e b_s + \mathrm{H.c.} \mright), \label{eq:Hq} \\
	H_{\mathrm{w}} &= -iv_g \int dx c^\dag_R(x) \frac{\partial}{\partial x} c_R(x) + iv_g \int dx c^\dag_L(x) \frac{\partial}{\partial x} c_L(x),\\
	H_{\mathrm{int}} &= \sum_{\eta = a, b} \int dx \delta(x - x_\eta) g_\eta \mleft[c^\dag_R(x) + c^\dag_L(x) \mright] b_e + \mathrm{H.c.},\\
	V &= \frac{U}{2} \mleft( b^\dag_e b^\dag_e b_e b_e + b^\dag_s b^\dag_s b_s b_s + 2 b^\dag_e b_e b^\dag_s b_s \mright). \label{eq:Vnonlinear}
\end{align}
Here, $H_{\mathrm{q}}$ describes the two transmon modes, which are referred to as the $e$-mode (transmon 1) and the $s$-mode (transmon 2), respectively. The operators $b_e$ ($b^\dag_e$) and $b_s$ ($b^\dag_s$) denote the annihilation (creation) operators of the corresponding mode. $\gamma_e$ is phenomenologically introduced to represent the decay rate of the $e$-mode into environmental modes other than the waveguide. $\omega_0$ and $\omega_s$ are the bare frequencies of the $e$-mode and $s$-mode, respectively. The exchange interaction in \eqref{eq:Hq} is generated by modulating the coupling between the two modes with strength $\Omega$ and frequency $\omega_d$. This interaction form is the result of going to a frame rotating at $\omega_d$ [using the transformation $U_\text{rot} = \exp \mleft( i \omega_d t b^\dag_s b_s \mright)$] and applying the rotating-wave approximation. The corresponding detuning is, as before, $\Delta_c = \omega_0 - \omega_s - \omega_d$. In the following, we focus on resonant driving, i.e., $\Delta_c = 0$.

The term $H_{\mathrm{w}}$ describes the propagating fields in the waveguide, where $c_{R(L)}(x)$ and $c^\dag_{R(L)}(x)$ are the annihilation and creation operators, respectively, of the right-moving (left-moving) waveguide modes at position $x$, with group velocity $v_g$. The interaction Hamiltonian $H_{\mathrm{int}}$ describes the coupling between the giant transmon molecule and the waveguide, with only the $e$-mode coupled to the waveguide. Finally, $V$ describes the nonlinear interactions, with $U$ determining the strengths of both the self-Kerr and cross-Kerr nonlinearities in the present model (for simplicity, we consider the case where the self-Kerr and cross-Kerr nonlinearities have the same strength)~\cite{blais2021circuit}. Such a model could be implemented in superconducting circuits using two nonlinearly coupled transmons together with suitable parametrically driven coupling elements~\cite{blais2021circuit, ye2021engineering, jin2013photon}. The coherent exchange interaction can, in principle, be controlled independently of the nonlinear interaction~\cite{jin2013photon}.


A bosonic Kerr mode reduces to an effective two-level system in the limit $U \to \infty$~\cite{chang2025non}. In the present model, the Kerr nonlinear term $V$ imposes an additional energy cost $U$ whenever a second excitation is introduced to the system. Consequently, multiple-excitation states are suppressed in the limit $U \to \infty$, restricting the dynamics to the zero- and single-excitation subspaces. With the equal Kerr coefficients chosen in \eqref{eq:Vnonlinear}, we have \(V=UN(N-1)/2\), where \(N\) is the total occupation of the two modes. The cross-Kerr term provides the nonlinear shift of the configuration with one excitation in each mode. We take \(U\to+\infty\) as a formal hard-core limit that restricts the two modes to the zero- and single-excitation subspaces. In this limit, the giant transmon molecule shown in \figpanel{fig1}{d} can be mapped onto an \emph{effective $\Lambda$-type three-level GA}~\cite{fang2016photon}, as illustrated in \figpanel{fig1}{c}. The quantum states $\ket{g}$, $\ket{e}$, and $\ket{s}$ denote the ground, excited, and metastable states of the effective GA, respectively, with $\ket{e}$ and $\ket{s}$ corresponding to a single excitation in the $e$- and $s$-modes of the original nonlinear system (i.e., $\ket{g}=\ket{0}_{\mathrm{sys}}$, $\ket{e} = b_e^\dag\ket{0}_{\mathrm{sys}}$, and $
\ket{s}=b_s^\dag\ket{0}_{\mathrm{sys}}$, with $\ket{0}_{\mathrm{sys}}\equiv|0_e,0_s\rangle$ the zero-excitation state of the system). The waveguide couples only to the bare \(|g\rangle\leftrightarrow|e\rangle\) transition at frequency \(\omega_0\). The bare \(|s\rangle\) state is metastable in the absence of the drive. A coherent drive of strength \(\Omega\) mixes \(|e\rangle\) and \(|s\rangle\) into dressed states. Within this subspace, the operators $b^\dag_m b_n$ correspond to $\ketbra{m}{n}$ ($m, n = e, s$).


Before proceeding, we clarify why the transmon-molecule description provides a natural and physically well-motivated starting point for our analysis of interacting two-photon scattering. In conventional treatments of two-photon scattering from a two-level atom coupled to a waveguide~\cite{gu2023correlated, fang2014one}, the atomic degree of freedom is often represented by a bosonic mode with a Kerr nonlinearity $U$, and the saturation of the two-level emitter is recovered by taking the limit $U \to \infty$. In such treatments, the bosonic nonlinear model primarily serves as a mathematical tool for constructing the interacting two-photon scattering state. Here, by contrast, the giant transmon molecule is directly associated with a superconducting transmon-based implementation. This allows the same microscopic model to describe both the underlying nonlinear circuit and, in the strong-nonlinearity limit, the effective few-level GA, while retaining a convenient framework for calculating interacting two-photon scattering states.
In the present work, by contrast, the bosonic nonlinear model is taken as the physical starting point, thereby providing a direct physical interpretation of the Kerr nonlinearity employed in the few-photon scattering calculation. In the zero- and single-excitation sectors, the nonlinear system reduces to an effective $\Lambda$-type three-level GA, which provides a convenient description of the single-photon scattering problem. For the two-photon problem, we return to the underlying bosonic representation, where the saturation constraint is implemented through the limit $U \to \infty$. Thus, the two representations used below describe different excitation sectors of the same underlying nonlinear system rather than different physical models.


\section{Single-photon scattering}
\label{sec-one}

We first briefly review the single-photon scattering properties of a $\Lambda$-type three-level GA [as shown in \figpanel{fig1}{c}], which reduces to a two-level GA [\figpanel{fig1}{b}] when the coherent field on the $\ket{e} \leftrightarrow \ket{s}$ transition is turned off (i.e., $\Omega=0$). The $\Lambda$-type three-level GA can be obtained from the two-mode nonlinear system in Eqs.~(\ref{h1})--(\ref{eq:Vnonlinear}) in the limit of large Kerr nonlinearity ($U \to \infty$). Although single-photon scattering in $\Lambda$-type GA systems has been extensively studied~\cite{du2021Lambda, chen2022nonreciprocal, du2021nonreciprocal, Zhao2022Lambda}, the results provide a useful basis for our subsequent analysis of two-photon scattering, both for calculations and as a comparison. 

In the single-excitation subspace, the scattering eigenstate can be written as
\begin{eqnarray}\label{egs}
	\ket{\phi(k)}_\alpha &=& \int dx \mleft[ \phi^\alpha_R(k,x) c^\dag_R(x) + \phi^\alpha_L(k,x) c^\dag_L(x) \mright] \ket{0,g} \nonumber\\
	&&+ u^\alpha_e(k) \ket{0,e} + u^\alpha_s(k) \ket{0,s} ,
\end{eqnarray}
where $\alpha = L, R$ labels the side from which the photon is incident, $\phi^\alpha_R(k,x)$ and $\phi^\alpha_L(k,x)$ are, respectively, the probability amplitudes for finding a right- or left-moving photon with wave number $k$ in the waveguide, $u^\alpha_e(k)$ and $u^\alpha_s(k)$ denote the probability amplitudes of the GA in states $\ket{e}$ and $\ket{s}$, respectively, and $\ket{0,v}$ ($v \in \{g, e, s\}$) denotes the waveguide vacuum with the GA in the state $\ket{v}$. For resonant driving (\(\Delta_c=0\)), we solve the stationary Schr\"odinger equation $H\ket{\phi(k)}_\alpha = E_k \ket{\phi(k)}_\alpha$, where $E_k$ is the energy of the incident photon. The resulting amplitude equations are given by (see \appref{appa} for details)
%
\begin{align}
	t_\alpha(k) &= \frac{\Delta_k \mleft( \Delta_k + i\frac{\gamma_e}{2} - \Gamma e^{i\varepsilon_\alpha \theta} \sin\varphi \mright) - \frac{\Omega^2}{4}}{\Delta_k \mleft[ \Delta_k + i\frac{\gamma_e}{2} + i\Gamma \mleft( 1 + e^{i\varphi} \cos\theta \mright) \mright] - \frac{\Omega^2}{4}}, \label{eqt3} \\
	r_\alpha(k) &= -\frac{i\Gamma \Delta_k \mleft( \cos\theta + \cos\varphi \mright)}{\Delta_k \mleft[ \Delta_k + i\frac{\gamma_e}{2} + i\Gamma \mleft( 1 + e^{i\varphi} \cos\theta \mright) \mright] - \frac{\Omega^2}{4}}, \label{eqr4} \\
	u^\alpha_e(k) &= \frac{\sqrt{v_g\Gamma/\pi} \Delta_k \cos \mleft[ \mleft( \varphi - \varepsilon_\alpha \theta \mright)/2 \mright]}{\Delta_k \mleft[ \Delta_k + i\frac{\gamma_e}{2} + i\Gamma \mleft( 1 + e^{i\varphi} \cos\theta \mright) \mright] - \frac{\Omega^2}{4}}, \label{eque5} \\
	u^\alpha_s(k) &= \frac{\frac{\Omega}{2} \sqrt{v_g\Gamma/\pi} \cos \mleft[ \mleft( \varphi - \varepsilon_\alpha \theta \mright)/2 \mright]}{\Delta_k \mleft[ \Delta_k + i\frac{\gamma_e}{2} + i\Gamma \mleft( 1 + e^{i\varphi} \cos\theta \mright) \mright] - \frac{\Omega^2}{4}}, \label{equs6}
\end{align}
with $\varepsilon_L = 1$ and $\varepsilon_R = -1$. Here, $t_{L(R)}(k)$ and $r_{L(R)}(k)$ are the transmission and reflection amplitudes, respectively, for a photon incident from the left (right), and $\Delta_k = E_k - \omega_0$ is the frequency detuning between the incident photon and the $\ket{g} \leftrightarrow \ket{e}$ transition, with $E_k = k v_g$ for the assumed linear waveguide dispersion~\cite{chen2022nonreciprocal}. Under the Markovian approximation, the propagation phase accumulated between the two coupling points is evaluated at the resonant wave vector, $\varphi = k_0 d$, where $k_0 = \omega_0 / v_g$. We furthermore identify $\Gamma = 2 g^2 / v_g$ as the total decay rate of the atomic excited state into the two waveguide propagation directions through the $\ket{e} \rightarrow \ket{g}$ transition at a single coupling point. 

Previous studies have shown that the coupling phase difference $\theta$ provides an effective means of controlling both photon scattering and atomic emission~\cite{wang2022chiral, du2022giant, chen2022nonreciprocal, du2025dressed, Du2023QST, joshi2023resonance, cai2023frequency, zhou2023chiral, Chen2024Rydberg, Wang2024, chai2025single, chai2026programmable, Yang2026}. In particular, under the phase condition $\theta \pm \varphi = \pi$ (mod $2\pi$), a photon incident from one side of the waveguide can be perfectly transmitted, as verified below. For the opposite incidence direction, the transmission probability can fall below unity when $\gamma_e\neq0$. This directional transparency provides a natural setting for exploring nonreciprocal photon transport and correlation. Therefore, throughout most of this work, we focus on the phase-matching condition $\varphi + \theta = \pi$, unless otherwise stated, to examine phase-dependent few-photon scattering.

We define $T_\alpha = |t_\alpha|^2$ and $R_\alpha = |r_\alpha|^2$ ($\alpha = L, R$) as the single-photon transmission and reflection probabilities, respectively. Under the phase-matching condition $\varphi+\theta=\pi$, the transmission amplitudes in \eqref{eqt3} reduce to
\begin{equation}
	t_{L/R}(k) = \frac{\Delta_k \mleft( \Delta_k + i\frac{\gamma_e}{2} - \Gamma e^{\pm i\theta} \sin\theta \mright) - \frac{\Omega^2}{4}}{\Delta_k \mleft[ \Delta_k + i\frac{\gamma_e}{2} + i\Gamma \mleft( 1 - e^{-i\theta} \cos\theta \mright) \mright] - \frac{\Omega^2}{4}},
    \label{eq:tLR-1ph-Lambda}
\end{equation}
Using
$i\mleft( 1 - e^{-i\theta} \cos\theta \mright) = -e^{-i\theta} \sin\theta$, 
one immediately finds $T_R = |t_R|^2 \equiv 1$. This perfect transmission originates from destructive interference between the excitation paths associated with the two spatially separated coupling points, which completely suppresses the excitation of the GA for right-incident photons, i.e., $u^R_e(k) = u^R_s(k) \equiv 0$. Moreover, under the same phase condition, \eqref{eqr4} gives $r_L = r_R = 0$, so the reflection is suppressed for incidence from either side.

\begin{figure}
	\centering
	\includegraphics[width=\linewidth]{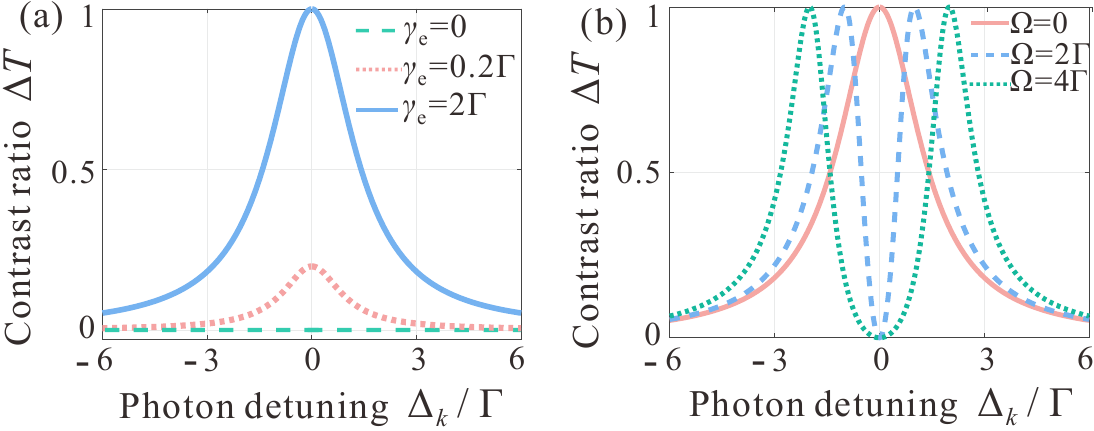}
	\caption{Single-photon scattering contrast ratio $\Delta T$ as a function of the normalized photon detuning $\Delta_k/\Gamma$ under the phase condition $\theta = \pi - \varphi = \pi/2$, for different values of (a) the external decay rate $\gamma_e$ and (b) the driving strength $\Omega$. We assume $\Omega = 0$ in panel (a) and $\gamma_e = 2\Gamma$ in panel (b).}
	\label{fig2}
\end{figure}

To quantify the nonreciprocity, we introduce the contrast ratio~\cite{chen2022nonreciprocal} $\Delta T = \mleft( T_R - T_L \mright) / \mleft( T_R + T_L \mright)$, which using \eqref{eq:tLR-1ph-Lambda} can be written as
%
\begin{equation}
	\Delta T = \frac{\gamma_e \Gamma \Delta_k^2 \sin^2\theta}{\mleft[ \Delta_k \mleft( \Delta_k - \Gamma \sin\theta \cos\theta \mright) - \frac{\Omega^2}{4} \mright]^2 + \mleft( \frac{\gamma^2_e}{4} + \Gamma^2 \sin^4\theta \mright) \Delta_k^2}.
    \label{eq:DeltaT-1ph-Lambda}
\end{equation}
A vanishing $\Delta T$ corresponds to reciprocal transmission, whereas $\Delta T\neq0$ signals nonreciprocity. Figure~\figpanelNoPrefix{fig2}{a} shows the contrast ratio $\Delta T$ as a function of detuning $\Delta_k$ for different values of external dissipation $\gamma_e$, fixing $\theta = \pi/2$ and setting $\Omega = 0$ (i.e., reducing the setup to a two-level GA). In the absence of external dissipation, $\gamma_e = 0$, one has $\Delta T = 0$, indicating reciprocal single-photon transmission. By contrast, a nonzero $\gamma_e$ gives rise to nonreciprocal transmission. This behavior results from the combined effects of broken time-reversal symmetry, introduced by the coupling phase difference, and non-Hermiticity associated with external dissipation~\cite{chen2022nonreciprocal, du2021nonreciprocal}. Furthermore, for $\theta = \pi/2$ and $\Omega = 0$, the contrast ratio can reach its maximum value $\Delta T = 1$. This happens when $\Delta_k \to 0$ (the incident photon is on resonance with the $\ket{g} \leftrightarrow \ket{e}$ transition) and $\gamma_e = 2\Gamma$, as shown by the blue solid curve in \figpanel{fig2}{a}.

The effect of a nonzero $\Omega$ (going back to the three-level $\Lambda$ GA with a drive on the $\ket{e} \leftrightarrow \ket{s}$ transition) is shown in \figpanel{fig2}{b}. Here, we plot the contrast ratio $\Delta T$ as a function of the detuning $\Delta_k$ for three different values of $\Omega$ with $\theta = \pi/2$ and $\gamma_e = 2\Gamma$. We observe that, for $\Omega \neq 0$, the maximum ratio $\Delta T = 1$ can be reached at finite detuning, while the central dip at $\Delta_k = 0$ corresponds to a transparency point with $t_L = t_R = 1$. At this transparency point, the drive suppresses excitation of \(|e\rangle\) for left incidence, giving \(u_e^L(k)=0\) [\eqref{eque5}]. These results indicate that the driving field provides an additional control knob for tuning single-photon nonreciprocity and for realizing single-photon diode operation in GA systems~\cite{cai2023frequency}.


\section{Two-photon scattering from a two-level giant atom}
\label{sec-two}

Having reviewed the single-photon scattering properties, we now turn to the two-photon scattering problem and investigate how the direction-dependent atomic-excitation properties established in \secref{sec-one} give rise to direction-dependent two-photon scattering in a two-level GA. Crucially, we assume that the external dissipation rate $\gamma_e$ is much smaller than the waveguide-induced decay rate $\Gamma$ (as can be achieved in experiments with GAs implemented as superconducting circuits~\cite{kannan2020waveguide}) and set $\gamma_e = 0$ in the following analysis. This restriction leads to one of the central results of this article: \emph{while external dissipation is essential for single-photon nonreciprocal scattering in a two-level GA, two-photon correlations can be direction dependent even in the absence of such loss}, as shown below. We further restrict our analysis to the Markovian regime, where the propagation time $\tau \equiv d/v_g$ between the two coupling points is much shorter than the characteristic atomic lifetime, i.e., $\Gamma \tau \ll 1$~\cite{du2021nonreciprocal}. In this regime, the propagation phase varies negligibly over the scattering bandwidth, including the dressed-state splittings introduced by the drive.


\subsection{Calculation approach}

We consider the case of a two-level GA coupled to the waveguide, which corresponds to the coherent field being switched off, i.e., $\Omega = 0$. In the model with two nonlinear modes, this choice of parameters leaves only the $e$ mode with its self-Kerr term.
%
%
We employ the LS equation to construct the interacting two-photon eigenstate in this model~\cite{gu2023correlated}. The saturation effect of the two-level GA is recovered by taking the limit $U \to \infty$ in the final expressions.

For $U = 0$, the two photons scatter independently. Let \(a_\alpha^\dagger(k)\) be the bosonic creation operator for the single-excitation scattering mode, with \(a_\alpha^\dagger(k)|0\rangle=|\phi(k)\rangle_\alpha\), where \(|0\rangle\) is the joint vacuum of the waveguide and the local modes. The two-photon scattering state is~\cite{zheng2013persistent, gao2024harnessing, shen2007strongly}
\begin{equation}
|\phi(k_1,k_2)\rangle_{\alpha_1\alpha_2}
=
a_{\alpha_1}^\dagger(k_1)a_{\alpha_2}^\dagger(k_2)|0\rangle .
\end{equation}
where $\alpha_j=L,R$ labels the incidence side of photon $j$.
The corresponding identity operator in the two-photon sector is
\begin{equation}
	I_2 = \frac{1}{2} \sum_{\alpha_1,\alpha_2} \int dk_1 dk_2 \ket{\phi(k_1,k_2)}_{\alpha_1\alpha_2} \bra{\phi(k_1,k_2)} .
\end{equation}

For $U \neq 0$, the Kerr term mediates an effective interaction between the two photons, and we denote the interacting two-photon eigenstate by $\ket{\psi(k_1,k_2)}_{\alpha_1\alpha_2}$. The LS equation relates the interacting and noninteracting scattering states according to~\cite{fang2014one}
\begin{equation}\label{igs}
\ket{\psi(k_1,k_2)}_{\alpha_1\alpha_2} = \ket{\phi(k_1,k_2)}_{\alpha_1\alpha_2} + G_0(E) V_e \ket{\psi(k_1,k_2)}_{\alpha_1\alpha_2} ,
\end{equation}
where $G_0(E) = 1 / (E - H_0 + i0^+)$ is the retarded Green's function of the noninteracting Hamiltonian $H_0$ (i.e., here, $H_0 \equiv H - V_e$ is the Hamiltonian in the absence of the Kerr term)~\cite{zheng2013persistent}, with $V_e = U b_e^\dag b_e (b_e^\dag b_e - 1) / 2$. The left- and right-moving components are proportional to $\exp(-ikx)$ and $\exp(ikx)$, respectively, with $k > 0$ the magnitude of the photon wave vector (see \appref{appa} for details). We set \(v_g=1\) hereafter, so that \(E=k_1+k_2\). In the Markovian continuum, the linearized detuning \(k-k_0\) is extended over the real line, with the propagation phase evaluated at \(k_0\). The spectral integrals over \(k_1\) and \(k_2\) therefore run from \(-\infty\) to \(+\infty\). 

Projecting \eqref{igs} onto the two-photon real-space basis ${}_{\!\alpha'_1\alpha'_2}\langle x_1 x_2|$ and taking the limit $U \to \infty$, we obtain~\cite{fang2014one}
\begin{equation}
	\begin{aligned}	
        &{}_{\!\alpha'_1\alpha'_2}\langle x_1x_2|\psi(k_1,k_2)\rangle_{\alpha_1\alpha_2}\\
        &= {}_{\!\alpha'_1\alpha'_2}\langle x_1x_2|\phi(k_1,k_2)\rangle_{\alpha_1\alpha_2}\\
	    &\quad -G^{\alpha'_1\alpha'_2}_{xb}(x_1,x_2) G^{-1}_{bb} \langle bb|\phi(k_1,k_2)\rangle_{\alpha_1\alpha_2},
	\end{aligned}
\end{equation}
where
\begin{equation}\label{gxd}
	\begin{aligned}	
        &G^{\alpha'_1\alpha'_2}_{xb}(x_1,x_2) \\	
        &= \frac{1}{2} \sum_{\alpha_1,\alpha_2} \int dk_1 dk_2 \frac{{}_{\!\alpha'_1\alpha'_2}\langle x_1x_2|\phi(k_1,k_2)\rangle_{\alpha_1\alpha_2}\langle\phi(k_1,k_2)|bb\rangle}{E - k_1 - k_2 + i0^+},
	\end{aligned}
\end{equation}
and
\begin{equation}\label{gdd}	
    G_{bb} = \frac{1}{2} \sum_{\alpha_1,\alpha_2} \int dk_1 dk_2 \frac{\langle bb|\phi(k_1,k_2)\rangle_{\alpha_1\alpha_2}\langle\phi(k_1,k_2)|bb\rangle}{E - k_1 - k_2 + i0^+}.
\end{equation}
The matrix elements in these equations are
\begin{align}
	\langle bb|\phi(k_1,k_2)\rangle_{\alpha_1\alpha_2} &= \sqrt{2} u^{\alpha_1}_e(k_1) u^{\alpha_2}_e(k_2), \\
	{}_{\!\alpha'_1\alpha'_2}\langle x_1x_2|\phi(k_1,k_2)\rangle_{\alpha_1\alpha_2} &= \frac{1}{\sqrt{2}} \mleft[ \phi^{\alpha_1}_{\alpha'_1}(k_1,x_1) \phi^{\alpha_2}_{\alpha'_2}(k_2,x_2) \mright. \nonumber\\
    &\quad \mleft. + \phi^{\alpha_2}_{\alpha'_1}(k_2,x_1) \phi^{\alpha_1}_{\alpha'_2}(k_1,x_2) \mright]
\end{align}
with $\alpha'_1=\alpha'_2$, and
\begin{align}
	{}_{\!\alpha'_1\alpha'_2}\langle x_1x_2|\phi(k_1,k_2)\rangle_{\alpha_1\alpha_2} &= \phi^{\alpha_1}_{\alpha'_1}(k_1,x_1) \phi^{\alpha_2}_{\alpha'_2}(k_2,x_2) \nonumber\\
    &\quad +\phi^{\alpha_2}_{\alpha'_1}(k_2,x_1) \phi^{\alpha_1}_{\alpha'_2}(k_1,x_2)
\end{align}
with $\alpha'_1 \neq \alpha'_2$. Here, $\ket{bb} = \mleft( b^\dag_e \mright)^2 \ket{0}_{\mathrm{sys}} / \sqrt{2}$ denotes the normalized two-excitation state of the $e$-mode, while $\alpha'_1 \alpha'_2 = \{RR, LL, RL\}$ label the directions of the two outgoing photons.


\subsection{Two photons incident from the left}

For two photons incident from the left side of the waveguide, i.e., $\alpha_1\alpha_2 = LL$, the asymptotic two-photon output state takes the form~\cite{shen2007strongly}
\begin{equation}\label{eigLL}
	\begin{aligned}
        \ket{\psi_{\rm out}(k_1,k_2)}_{LL}
		=& \int dx_1 dx_2 \mleft[ \frac{f^{(LL)}_{RR}(x_1,x_2)}{\sqrt{2}} c^\dag_R(x_1) c^\dag_R(x_2) \mright. \\
		&+ \frac{f^{(LL)}_{LL}(x_1,x_2)}{\sqrt{2}} c^\dag_L(x_1) c^\dag_L(x_2) \\
		&+ \mleft. f^{(LL)}_{RL}(x_1,x_2) c^\dag_R(x_1) c^\dag_L(x_2) \mright] \ket{0},
	\end{aligned}
\end{equation}
where
\begin{equation}
	f^{(LL)}_{\alpha'_1\alpha'_2}(x_1,x_2) = {}_{\!\alpha'_1\alpha'_2}\langle x_1x_2|\psi_{\rm out}(k_1,k_2)\rangle_{LL}.
\end{equation}
Specifically, $f^{(LL)}_{RR}(x_1,x_2)$ and $f^{(LL)}_{LL}(x_1,x_2)$ describe the cases in which both photons are transmitted or reflected, respectively, while $f^{(LL)}_{RL}(x_1,x_2)$ corresponds to one transmitted and one reflected photon. These amplitudes are obtained by matching to the stationary scattering state in the corresponding output regions, with \(x_j>x_b\) for right-moving photons and \(x_j<x_a\) for left-moving photons.

Using \eqref{eigLL} and the phase-matching condition $\varphi+\theta=\pi$, we have
\begin{equation}
\begin{aligned}
f_{LL}^{(LL)}(x_1,x_2)&=0
&& (x_1,x_2<x_a),\\
f_{RL}^{(LL)}(x_1,x_2)&=0
&& (x_1>x_b,\ x_2<x_a).
\end{aligned}
\end{equation}
and the two-photon transmission wave function can be expressed as
\begin{equation}\label{cwf}
	f^{(LL)}_{RR}(x_1,x_2) = \frac{\sqrt{2} e^{iE x_c}}{2\pi} \mleft[ \cos(k_r x_r) t_L(k_1) t_L(k_2) - B_{k_1k_2}(x_1,x_2) \mright], 
\end{equation}
where (see \appref{appb} for details)
\begin{equation}
	B_{k_1k_2}(x_1,x_2) = -\frac{\Gamma^2 \mleft[ 1 - \cos(2\theta) \mright]^2 e^{i \mleft( \frac{E}{2} - \omega_0 \mright) |x_r|} e^{-\Gamma \mleft( 1 - e^{-i\theta} \cos\theta \mright) |x_r|}}{\mleft[ \frac{E}{2} - \omega_0 + i\Gamma \mleft( 1 - e^{-i\theta} \cos\theta \mright) \mright]^2 - k^2_r} .
\end{equation}
Here $k_r = (k_1 - k_2)/2$ is half the energy difference between the two incident photons, and $x_c = (x_1 + x_2)/2$ and $x_r = x_2 - x_1$ are the center-of-mass and relative coordinates of the two photons, respectively. The first term on the right-hand side of \eqref{cwf} represents \emph{two-photon coherent scattering}. The second term, $B_{k_1k_2}(x_1,x_2)$, describes the interaction-induced photon--photon correlations and is usually referred to as the \emph{two-photon bound-state contribution}~\cite{shen2007strongly}. \appref{appc} verifies the Dirac-$\delta$ normalization of the asymptotic two-photon output state. 

From the above, defining $\delta E = E/2 - \omega_0$, we arrive at
\begin{equation}\label{ttl}
	\begin{aligned}
		f^{(LL)}_{RR}(x_1,x_2) &= \frac{\sqrt{2} e^{iEx_c}}{2\pi} \mleft[ \cos(k_r x_r) \frac{\mleft( \delta E - \Gamma e^{i\theta} \sin\theta \mright)^2 - k^2_r}{\mleft( \delta E + i\Gamma_{\mathrm{eff}} \mright)^2 - k^2_r} \mright. \\
        &\quad \mleft. + \frac{4\Gamma^2 \sin^4\theta}{\mleft( \delta E + i\Gamma_{\mathrm{eff}} \mright)^2 - k^2_r} e^{i (\delta E - \Gamma \sin\theta \cos\theta) |x_r|}e^{-\Gamma \sin^2\theta |x_r|} \mright]
	\end{aligned}
\end{equation}
with $\Gamma_{\mathrm{eff}} = \Gamma \mleft( 1 - e^{-i\theta} \cos\theta \mright)$. The real part $\mathrm{Re}(\Gamma_{\mathrm{eff}}) = \Gamma \sin^2\theta$ is the effective decay rate of the excited-state amplitude, while the imaginary part $\mathrm{Im}(\Gamma_{\mathrm{eff}}) = \Gamma \sin\theta \cos\theta$ gives the Lamb shift induced by the GA self-interference. 

\begin{figure*}
	\centering
	\includegraphics[width=\linewidth]{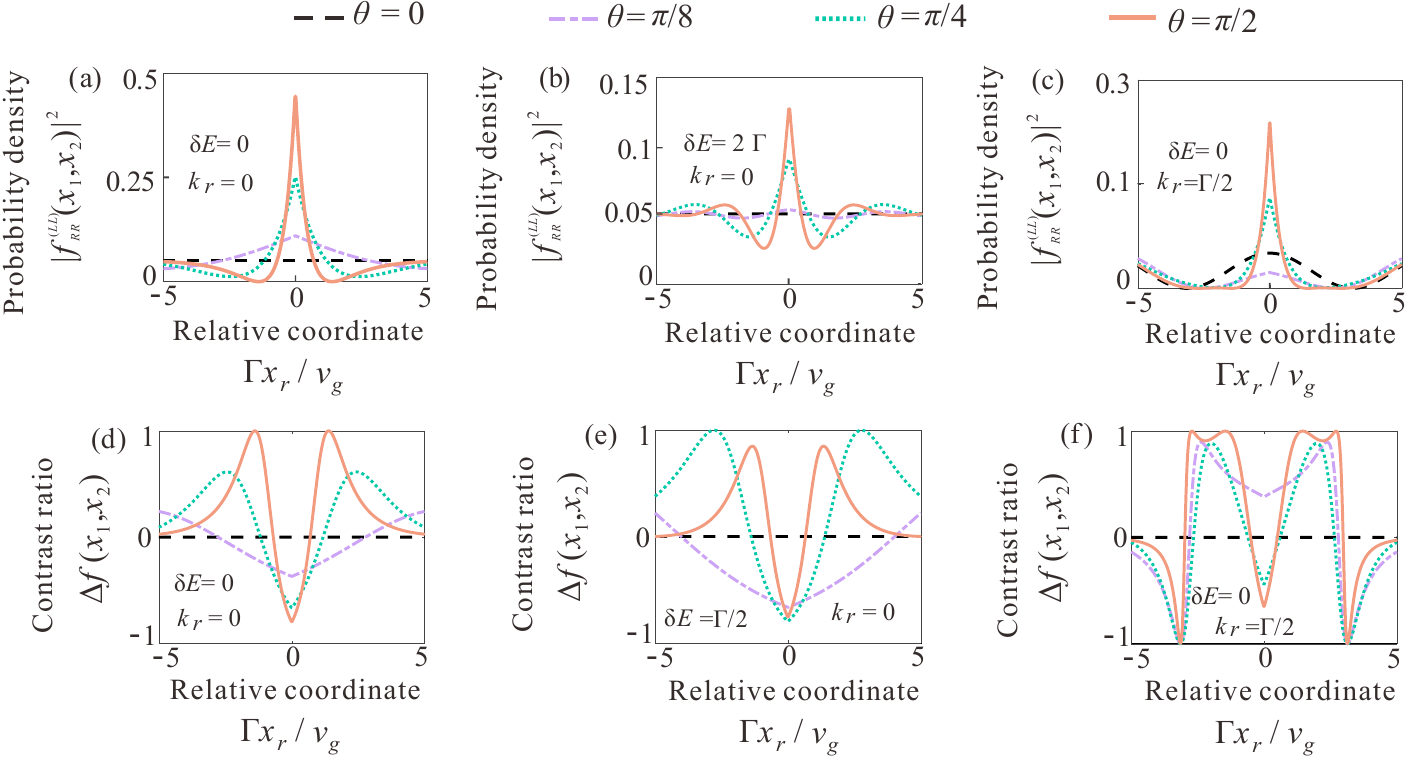}
	\caption{Two-photon probability densities and scattering contrast ratios for a two-level GA.
    (a)--(c) Transmitted two-photon probability density $|f^{(LL)}_{RR}(x_1,x_2)|^2$ as a function of the dimensionless relative coordinate $\Gamma x_r/v_g$ for different values of the coupling phase difference $\theta$, with $\delta E=E/2-\omega_0$ and $k_r=(k_1-k_2)/2$. 
    (d)--(f) Local two-photon scattering contrast ratio $\Delta f(x_1,x_2)$ [see \eqref{Df}] as a function of $\Gamma x_r/v_g$ for different values of $\theta$. We assume $\delta E=k_r=0$ in panels (a) and (d), $\delta E=2\Gamma$ and $k_r=0$ in panel (b), $\delta E=0$ and $k_r=\Gamma / 2$ in panels (c) and (f), and $\delta E=\Gamma / 2$ and $k_r=0$ in panel (e). The black dashed, magenta dash-dotted, green dotted, and coral solid curves correspond to $\theta=0$, $\pi/8$, $\pi/4$, and $\pi/2$, respectively. The calculations use $v_g=1$.}
	\label{fig3}
\end{figure*}

We now examine the effect of the coupling phase difference $\theta$ on the transmitted two-photon probability density $|f^{(LL)}_{RR}(x_1,x_2)|^2$. Figures~\figpanelNoPrefix{fig3}{a}--\figpanelNoPrefix{fig3}{c} show its spatial dependence for several values of $\theta$, for different detunings between the two photons as well as between the photons and the GA. We observe that the two-photon transmission behavior can be strongly modified by tuning $\theta$. 

We first consider two incident photons with equal energies, both resonant with the $\ket{g} \leftrightarrow \ket{e}$ transition, i.e., $k_1 = k_2 = \omega_0$. In this case, $\delta E = k_r = 0$, and \eqref{ttl} reduces to
\begin{equation}\label{fll}
	\begin{aligned}
	f^{(LL)}_{RR}(x_1,x_2) &= \frac{\sqrt{2} e^{iEx_c}}{2\pi} \mleft[ \frac{\Gamma^2 e^{2i\theta} \sin^2\theta}{\mleft( \Gamma \sin\theta \cos\theta - i\Gamma \sin^2\theta \mright)^2} \mright. \\
    &\quad \mleft. + \frac{4\Gamma^2 \sin^4\theta e^{-i\Gamma \sin\theta \cos\theta |x_r|} e^{-\Gamma \sin^2\theta |x_r|}}{\mleft(\Gamma \sin\theta \cos\theta - i\Gamma \sin^2\theta \mright)^2} \mright] .
	\end{aligned}
\end{equation}
As shown in \figpanel{fig3}{a}, the central peak in the transmitted two-photon probability density at $x_r = 0$ becomes progressively more pronounced as $\theta$ increases from 0 to $\pi/2$. This enhancement originates from the two-photon bound-state contribution, which is the second term on the right-hand side of \eqref{fll}. Restoring $v_g$, which was set to unity in the derivation above, the bound-state amplitude decays as $\exp[-\Gamma\sin^2\theta|x_r|/v_g]$, giving the characteristic correlation length
\begin{equation}
\xi_{\rm corr} = \frac{v_g}{\operatorname{Re}(\Gamma_{\mathrm{eff}})} = \frac{v_g}{\Gamma \sin^2\theta}.
\end{equation}
Consequently, decreasing $\theta$ increases the spatial range of the correlated contribution. At fixed $x_r$, the bound-state contribution vanishes as $\theta\to0$, even though its decay length diverges. At $\theta=0$ ($\varphi=\pi$), destructive interference decouples the GA from the waveguide and the transmitted state is the free two-photon state. Note that \eqref{fll} should be understood in the limiting sense at $\theta = 0$, since its individual terms take an indeterminate $0/0$ form.
For sufficiently large $x_r$, the two-photon bound-state contribution is exponentially suppressed, and the transmitted wave function is dominated by the independent two-photon coherent scattering contribution. 

We next consider the case in which the two incident photons have the same energy (i.e., $k_r = 0$), but with a finite detuning $\delta E = 2\Gamma$ from the GA transition, as shown in \figpanel{fig3}{b}. In this case, the transmitted two-photon probability density exhibits a damped oscillatory profile as a function of the relative coordinate $x_r$. This behavior arises from the interference between the coherent and bound-state contributions, with the latter carrying the phase factor $\exp \mleft[i (\delta E - \Gamma \sin\theta \cos\theta) |x_r|/v_g \mright]$. The corresponding spatial oscillation period is therefore  $2\pi v_g / |\delta E - \Gamma \sin\theta \cos\theta|$. Varying $\theta$ thus changes both the oscillation period and the decay length of the bound-state contribution, leading to a $\theta$-dependent oscillatory behavior. 

A similar oscillatory feature is also observed in \figpanel{fig3}{c}, where $\delta E = 0$ and $k_r = \Gamma / 2$, i.e., the two photons have different energies, and their total energy equals twice the bare GA transition energy. However, the physical origin of these oscillations is different from that in \figpanel{fig3}{b}. In this case, the oscillation is mainly caused by the factor $\cos(k_r x_r)$ in the two-photon coherent scattering term, i.e., the first term on the right-hand side of \eqref{ttl}. Near $x_r = 0$, the bound-state contribution becomes significant and modifies the oscillatory profile. For a large relative coordinate $x_r$, the correlated component is exponentially suppressed, and the profile approaches $|f^{(LL)}_{RR}(x_1,x_2)|^2 \propto |\cos(k_rx_r)|^2$.


\subsection{Two photons incident from the right}

By contrast, when two photons are incident from the right side of the waveguide, i.e., $\alpha_1\alpha_2 = RR$, the corresponding two-photon output state can be written as
\begin{equation}\label{eigRR}
	\begin{aligned}
		|\psi_{\rm out}(k_1,k_2)\rangle_{RR}
		=& \int dx_1 dx_2 \mleft[ \frac{f^{(RR)}_{RR}(x_1,x_2)}{\sqrt{2}} c^\dag_R(x_1) c^\dag_R(x_2) \mright. \\
		&+ \frac{f^{(RR)}_{LL}(x_1,x_2)}{\sqrt{2}} c^\dag_L(x_1) c^\dag_L(x_2) \\
		&+ \mleft. f^{(RR)}_{RL}(x_1,x_2) c^\dag_R(x_1) c^\dag_L(x_2) \mright]\ket{0}
	\end{aligned}
\end{equation}
with
\begin{equation}
	f^{(RR)}_{\alpha'_1\alpha'_2}(x_1,x_2) = {}_{\!\alpha'_1\alpha'_2}\langle x_1x_2|\psi_{\rm out}(k_1,k_2)\rangle_{RR}.
\end{equation}
The transmitted two-photon wave function is given by (see \appref{appb} for details)
\begin{equation}\label{ttr}
	\begin{aligned}
	f^{(RR)}_{LL}(x_1,x_2) &= \frac{\sqrt{2} e^{-iEx_c}}{2\pi} \cos(k_rx_r) t_R(k_1) t_R(k_2) \\
    &= \frac{\sqrt{2} e^{-iEx_c}}{2\pi} \cos(k_rx_r) ,
	\end{aligned}
\end{equation}
while the other two components vanish: 
\begin{equation}
\begin{aligned}
f_{RR}^{(RR)}(x_1,x_2)&=0
&& (x_1,x_2>x_b),\\
f_{RL}^{(RR)}(x_1,x_2)&=0
&& (x_1>x_b,\ x_2<x_a).
\end{aligned} 
\end{equation}

Notably, $f^{(RR)}_{LL}(x_1,x_2)$ is completely independent of the coupling phase difference $\theta$ under the condition $\varphi + \theta = \pi$. This behavior follows directly from the single-photon scattering properties. Under this phase condition, the destructive interference between the two coupling points makes the GA ``transparent'' to photons incident from the right, yielding $t_R(k) = 1$ and $r_R(k) = u^R_e(k) = 0$. Consequently, the GA cannot be excited and therefore cannot mediate an effective photon--photon interaction. The two photons thus propagate independently through the waveguide without generating a correlated bound-state contribution, and $f^{(RR)}_{LL}(x_1,x_2)$ reduces to the symmetrized two-photon plane-wave component.


\subsection{Nonreciprocal two-photon correlations}
\label{sec-tc}

As can be seen by comparing Eqs.~(\ref{cwf}) and (\ref{ttr}), the two-photon transmission wave functions for incidence from the two sides of the waveguide are different. This difference originates from the two-photon bound-state term $B_{k_1k_2}(x_1,x_2)$, which appears in \eqref{cwf} but is absent in \eqref{ttr}. Thus, even in the absence of external atomic dissipation ($\gamma_e = 0$), nonreciprocity emerges in the spatial two-photon correlations, i.e., $|f^{(RR)}_{LL}(x_1,x_2)|^2 \neq |f^{(LL)}_{RR}(x_1,x_2)|^2$ at the same relative coordinate $x_r$. However, this \emph{local nonreciprocity of correlations} does not imply nonreciprocal total transmission. In the absence of additional photon-loss channels, the two-photon scattering process remains unitary. For a normalized incident wave packet, the total outgoing probability is conserved and, under the present phase-matching condition where reflection is suppressed, the total transmission probability remains unity for incidence from either side.

To quantify the local nonreciprocity in the two-photon correlations, we introduce the local two-photon scattering contrast ratio
\begin{equation}\label{Df}
	\Delta f(x_1,x_2) = \frac{|f^{(RR)}_{LL}(x_1,x_2)|^2 - |f^{(LL)}_{RR}(x_1,x_2)|^2}{|f^{(RR)}_{LL}(x_1,x_2)|^2 + |f^{(LL)}_{RR}(x_1,x_2)|^2}.
\end{equation}
The contrast is defined wherever the sum of the two coincidence densities is nonzero. Figures~\figpanelNoPrefix{fig3}{d}--\figpanelNoPrefix{fig3}{f} show $\Delta f(x_1,x_2)$ as a function of the relative coordinate $x_r$, for different detunings between the two photons as well as between the photons and the GA. For $k_r = \delta E = 0$ and $\theta = \pi/2$, $\Delta f(x_1,x_2)$ reaches its maximum value, $\Delta f(x_1,x_2) = 1$, at $x_r/v_g = \pm\Gamma^{-1} \ln 4$, as shown by the coral solid curve in \figpanel{fig3}{d}. More generally, the maximal local nonreciprocity [i.e., $\Delta f(x_1,x_2) = \pm1$] can also be achieved by tuning the frequencies of the incident photons or the coupling phase difference $\theta$, as shown in Figs.~\figpanelNoPrefix{fig3}{e} and \figpanelNoPrefix{fig3}{f}.

To further characterize the direction-dependent two-photon correlations, we consider the normalized second-order correlation function $g^{(2)}$, which is widely used to characterize photon statistics~\cite{scully1997quantum}. In waveguide QED, such correlations can be experimentally accessed through coincidence measurements using single-photon detectors placed at the output ports of the waveguide~\cite{van2025resonant} or through homodyne or heterodyne detection~\cite{Gu2017, Eichler2012}. 

For photons incident from either side, we define~\cite{fang2014one}
\begin{equation}
\begin{split}
&g^{(2)}_{\alpha'}(x_r) = \\ &\frac{{}_{\!\alpha\alpha}\langle\psi_{\rm out}(k_1,k_2)| c^\dag_{\alpha'}(x_1) c^\dag_{\alpha'}(x_2) c_{\alpha'}(x_2) c_{\alpha'}(x_1)|\psi_{\rm out}(k_1,k_2)\rangle_{\alpha\alpha}}{4|\,{}_{\!\alpha'}\langle x_1|\phi(k_1)\rangle_{\alpha}|^2 |\,{}_{\!\alpha'}\langle x_2|\phi(k_2)\rangle_{\alpha}|^2}.
\end{split}
\end{equation}
Here $\alpha$ labels the incidence side and $\alpha'$ the transmitted direction, with both $x_1$ and $x_2$ in the corresponding output region. We normalize the coincidence density using the single-photon transmission rates. This gives
\begin{equation}\label{g2r}
	g^{(2)}_R(x_r) = \mleft| \cos(k_r x_r) + \frac{4\Gamma^2 \sin^4\theta e^{i\delta E|x_r|} e^{-\Gamma (1 - e^{-i\theta} \cos\theta)|x_r|}}{\mleft( \delta E - \Gamma e^{i\theta} \sin\theta \mright)^2 - k^2_r}\mright|^2,
\end{equation}
and
\begin{equation}\label{g2l}
	g^{(2)}_L(x_r) = |\cos(k_rx_r)|^2.
\end{equation}
For $\delta E = k_r = 0$ and $\theta = 0$, \eqref{g2r} should be understood in the limiting sense $\theta\to0$, yielding $g_R^{(2)}(x_r) = 1$. 

These expressions show that, although the overall two-photon transmission is reciprocal, the spatial photon correlations depend strongly on the incidence direction. Such behavior, where the transmission remains reciprocal while directionality emerges in quantum correlations, can be viewed as a form of \emph{quantum nonreciprocity}~\cite{jiao2020nonreciprocal}. In the present system, this quantum nonreciprocity manifests itself specifically through the direction-dependent two-photon correlations induced by the nonlinear scattering process.

\begin{figure*}
	\centering
	\includegraphics[width=\linewidth]{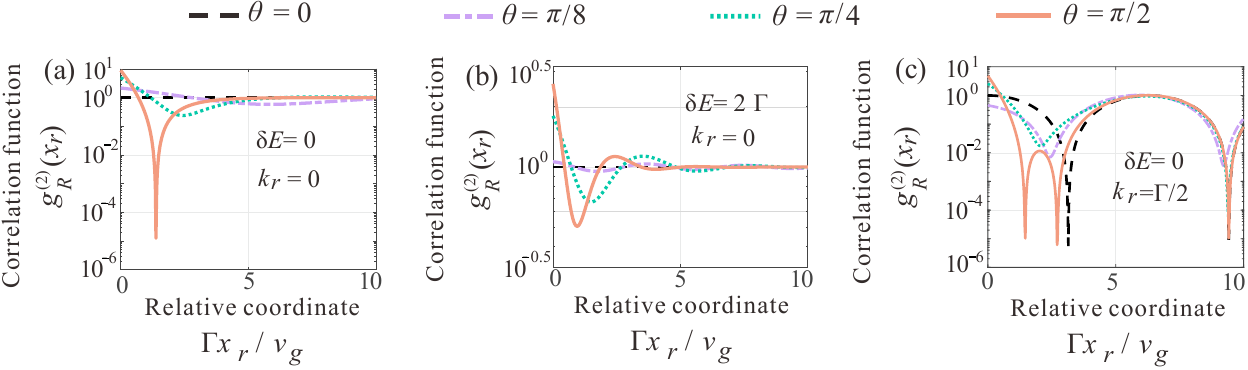}
	\caption{Normalized second-order correlation function $g^{(2)}_R(x_r)$ of the transmitted photons [\eqref{g2r}] as a function of the dimensionless relative coordinate $\Gamma x_r/v_g$ for different values of the coupling phase difference $\theta$. The parameters are (a) $\delta E=k_r=0$, (b) $\delta E=2\Gamma$ and $k_r=0$, and (c) $\delta E=0$ and $k_r=\Gamma / 2$. The black dashed, magenta dash-dotted, green dotted, and coral solid curves correspond to $\theta=0$, $\pi/8$, $\pi/4$, and $\pi/2$, respectively. We set $v_g=1$.}
	\label{fig4}
\end{figure*}

Figure~\ref{fig4} shows the normalized second-order correlation function $g^{(2)}_R(x_r)$ of the two transmitted photons for incidence from the left, as a function of the relative coordinate $x_r$, for different detunings between the two photons as well as between the photons and the GA, and for different coupling phase differences $\theta$. In each plot, the case of two transmitted photons for incidence from the right instead, $g^{(2)}_L(x_r)$, coincides with the $\theta = 0$ result for $g^{(2)}_R(x_r)$, regardless of $\theta$. 

In \figpanel{fig4}{a}, we study the case $\delta E = k_r = 0$, i.e., both photons are resonant with the atomic transition. For nonzero $\theta$, we see that the transmitted photons exhibit pronounced bunching at zero relative separation, $x_r = 0$, whereas their correlation approaches the uncorrelated limit [$g^{(2)}_R(x_r) \to 1$] for large $x_r$. For $\theta=\pi/2$, the interference between the coherent-scattering and bound-state contributions also produces a pronounced dip with $g^{(2)}_R(x_r) \ll 1$ at $|x_r|=(v_g/\Gamma)\ln 4$. Since \(g_L^{(2)}(x_r)=1\), the local contrast ratio \(\Delta f\) reaches its maximum at this separation [\figpanel{fig3}{d}]. This result can be understood as follows. In the case of $\delta E = k_r = 0$, the local nonreciprocity can reach the maximum value $\Delta f(x_1,x_2) = 1$ at $x_r = \Gamma^{-1} \ln 4$. At this point, the probability density $|f^{(LL)}_{RR}(x_1,x_2)|^2 = 0$ when $\theta = \pi/2$, indicating that the two-photon coincidence density vanishes at this relative coordinate.

Figure~\figpanelNoPrefix{fig4}{b} shows $g^{(2)}_R(x_r)$ for $\delta E = 2\Gamma$ and $k_r = 0$. In this case, the bound-state contribution carries a spatially varying phase and strongly reshapes the correlation profile near $x_r = 0$. Depending on $\theta$, its interference with the coherent-scattering contribution leads to alternating bunching and antibunching features. 

Finally, \figpanel{fig4}{c} considers two incident photons with different energies. The black dashed curve shows the coherent-scattering baseline \(\cos^2(k_r x_r)\) arising from bosonic exchange. The bound-state contribution changes the positions and depths of the coincidence minima relative to this baseline. As the photon separation increases, the bound-state contribution decays, and the coincidence profiles for both incidence directions approach the same exchange baseline.


\section{Two-photon scattering from a driven three-level giant atom}
\label{sec-ex}

We now turn to the two-photon scattering problem for a $\Lambda$-type three-level GA. Here, compared to the two-level GA in \secref{sec-two}, we add a coherent field that couples the states $\ket{e}$ and $\ket{s}$ (see \secref{sea}), giving rise to a dressed-state structure and additional scattering pathways. Such coherent driving is known to produce rich quantum-optical phenomena, including the Mollow triplet~\cite{mollow1969power}, Autler--Townes splitting~\cite{Autler1955}, and electromagnetically induced transparency (EIT)~\cite{fleischhauer2005electro}. More importantly for the present study, the coherent field provides an additional control knob for manipulating photon scattering. As discussed in \secref{sec-one}, it can strongly modify the single-photon nonreciprocal response. We now investigate how the same coherent drive affects the two-photon scattering and correlations.


\subsection{Calculation overview}

Following the same procedures as for the two-level GA case (see \secref{sec-two}), starting from the two-mode nonlinear system in Eqs.~(\ref{h1})--(\ref{eq:Vnonlinear}) and taking the limit of large Kerr nonlinearity ($U \to \infty$), we obtain the projection of the two-photon interacting eigenstate onto the real-space basis as
\begin{equation}\label{eq33}
	\begin{aligned}
	{}_{\!\alpha'_1\alpha'_2}\langle x_1x_2|&\psi'(k_1,k_2)\rangle_{\alpha_1\alpha_2} = {}_{\!\alpha'_1\alpha'_2}\langle x_1x_2|\phi(k_1,k_2)\rangle_{\alpha_1\alpha_2} \\
	&-\sum_{m,n=1}^3 G^{\alpha'_1\alpha'_2}_m(x_1,x_2) \mleft( G^{-1} \mright)_{mn} \langle n|\phi(k_1,k_2)\rangle_{\alpha_1\alpha_2},
	\end{aligned}
\end{equation}
where $G$ is the Green's-function matrix in the two-excitation subspace:
\begin{equation}
	G=\begin{pmatrix}
		G_{11} & G_{12} & G_{13} \\
		G_{21} & G_{22} & G_{23} \\
		G_{31} & G_{32} & G_{33}
	\end{pmatrix}.
\end{equation}
The basis states spanning this subspace are $\ket{1} = \mleft( b^\dag_e \mright)^2 \ket{0}_{\mathrm{sys}} / \sqrt{2}$, $\ket{2} = b^\dag_e b^\dag_s \ket{0}_{\mathrm{sys}}$, and $\ket{3} = \mleft( b^\dag_s \mright)^2 \ket{0}_{\mathrm{sys}} / \sqrt{2}$, which correspond to, respectively, two excitations in mode $e$, one excitation in each mode, and two excitations in mode $s$. The explicit expressions for $G^{\alpha'_1\alpha'_2}_m(x_1,x_2)$ and $G_{mn}$ are given in \appref{appb}.

We first consider two photons incident from the left side of the waveguide. The asymptotic two-photon output state can be written as
\begin{equation}
	\begin{aligned}
		|\psi'_{\rm out}(k_1,k_2)\rangle_{LL} =& \int dx_1 dx_2 \mleft[ \frac{f^{(LL)'}_{RR}(x_1,x_2)}{\sqrt{2}} c^\dag_R(x_1) c^\dag_R(x_2) \mright. \\
		&+ \frac{f^{(LL)'}_{LL}(x_1,x_2)}{\sqrt{2}} c^\dag_L(x_1) c^\dag_L(x_2) \\
		&+ \mleft. f^{(LL)'}_{RL}(x_1,x_2) c^\dag_R(x_1) c^\dag_L(x_2) \mright] \ket{0}
	\end{aligned}
\end{equation}
with
\begin{equation}
	f^{(LL)'}_{\alpha'_1\alpha'_2}(x_1,x_2) = {}_{\!\alpha'_1\alpha'_2}\langle x_1x_2|\psi'_{\rm out}(k_1,k_2)\rangle_{LL}.
\end{equation}

Under the phase-matching condition $\varphi + \theta = \pi$, the reflected components vanish, i.e., $f^{(LL)'}_{LL}(x_1,x_2) = f^{(LL)'}_{RL}(x_1,x_2) = 0$. The transmitted two-photon wave function becomes
\begin{equation}
		f^{(LL)'}_{RR}(x_1,x_2) = \frac{\sqrt{2} e^{iEx_c}}{2\pi} \mleft[ \cos(k_r x_r) t_L(k_1) t_L(k_2) - B'_{k_1k_2}(x_1,x_2) \mright] .
        \label{fRRLLprime}
\end{equation}
The term $B'_{k_1k_2}(x_1,x_2)$ arises from the second term on the right-hand side of \eqref{eq33}. To elucidate the spatial structure of the correlated contribution, we write $B'_{k_1k_2}(x_1,x_2)$ in the generic form
\begin{equation}\label{tpb}
	B'_{k_1k_2}(x_1,x_2) = A_1 e^{i(\delta E - \lambda_1) |x_r|} + A_2 e^{i(\delta E - \lambda_2) |x_r|},
\end{equation}
where
\begin{equation}
	\lambda_{1,2} = \frac{1}{2} \mleft( \Gamma e^{-i\theta} \sin\theta \pm \sqrt{\Omega^2 + \Gamma^2 e^{-2i\theta} \sin^2\theta} \mright) .
    \label{lambda12}
\end{equation}
The coefficients \(A_1\) and \(A_2\) are determined by the Green's functions and are independent of \(x_r\). The two dressed-state poles lie at \(\omega_0+\lambda_j\), with amplitude decay rates \(-\mathrm{Im}\,\lambda_j\).

For comparison, we next consider two photons incident from the right side of the waveguide. The transmitted two-photon wave function is given by
\begin{equation}\label{3tc}
	\begin{aligned}
	    f^{(RR)'}_{LL}(x_1,x_2) &= {}_{\!LL}\langle x_1x_2|\phi(k_1,k_2)\rangle_{RR} \\
        &\quad -\sum_{m,n=1}^3 G^{LL}_m(x_1,x_2)(G^{-1})_{mn} \langle n|\phi(k_1,k_2)\rangle_{RR} ,
	\end{aligned}
\end{equation}
where
\begin{equation}
	\begin{aligned}
	&G^{LL}_m(x_1, x_2) = {}_{\!LL}\langle x_1x_2|G_0(E)|m\rangle \\
	&= \frac{1}{2} \sum_{\alpha_1,\alpha_2} \int dk_1 dk_2 \frac{{}_{\!LL}\langle x_1x_2|\phi(k_1,k_2)\rangle_{\alpha_1\alpha_2}\langle\phi(k_1,k_2)|m\rangle}{E - k_1 - k_2 + i0^+}.
	\end{aligned}
\end{equation}
Under the phase-matching condition, $G^{LL}_m(x_1, x_2) = 0$, so the interaction-induced contribution vanishes. Consequently, \eqref{3tc} reduces to
\begin{equation}
	f^{(RR)'}_{LL}(x_1,x_2) = \frac{\sqrt{2}e^{-iEx_c}}{2\pi} \cos(k_rx_r) t_R(k_1) t_R(k_2).
\end{equation}
Since $t_R(k) = 1$ under the same phase-matching condition, the two photons propagate independently through the waveguide without generating a correlated bound-state contribution, even in the presence of the coherent drive.


\subsection{Effect of the drive}

In the following, we discuss the effect of the driving strength $\Omega$ on the two-photon scattering, focusing on the case $\theta = \pi/2$. We first consider two photons incident from the left with equal energies and resonant with the $\ket{g} \leftrightarrow \ket{e}$ transition (i.e., $k_r = \delta E = 0$). For resonant driving with \(\Omega\ne0\) and \(\Delta_c=0\), destructive interference between the dressed-state excitation pathways suppresses the excitation of $\ket{e}$, yielding $u^L_e(k) = 0$. The only local two-excitation component of the \(U=0\) reference state then has both excitations in the \(s\) mode. The drive couples the \(s\) mode to the \(e\) mode, leading to a configuration with one excitation in each mode. Both configurations are excluded in the hard-core limit, so the two-photon bound-state contribution vanishes, i.e., $B'_{k_1k_2}(x_1,x_2) = 0$. Consequently, the two transmitted photons are described by the coherent-scattering contribution and exhibit no interaction-induced correlations.

\begin{figure}
	\centering
	\includegraphics[width=\linewidth]{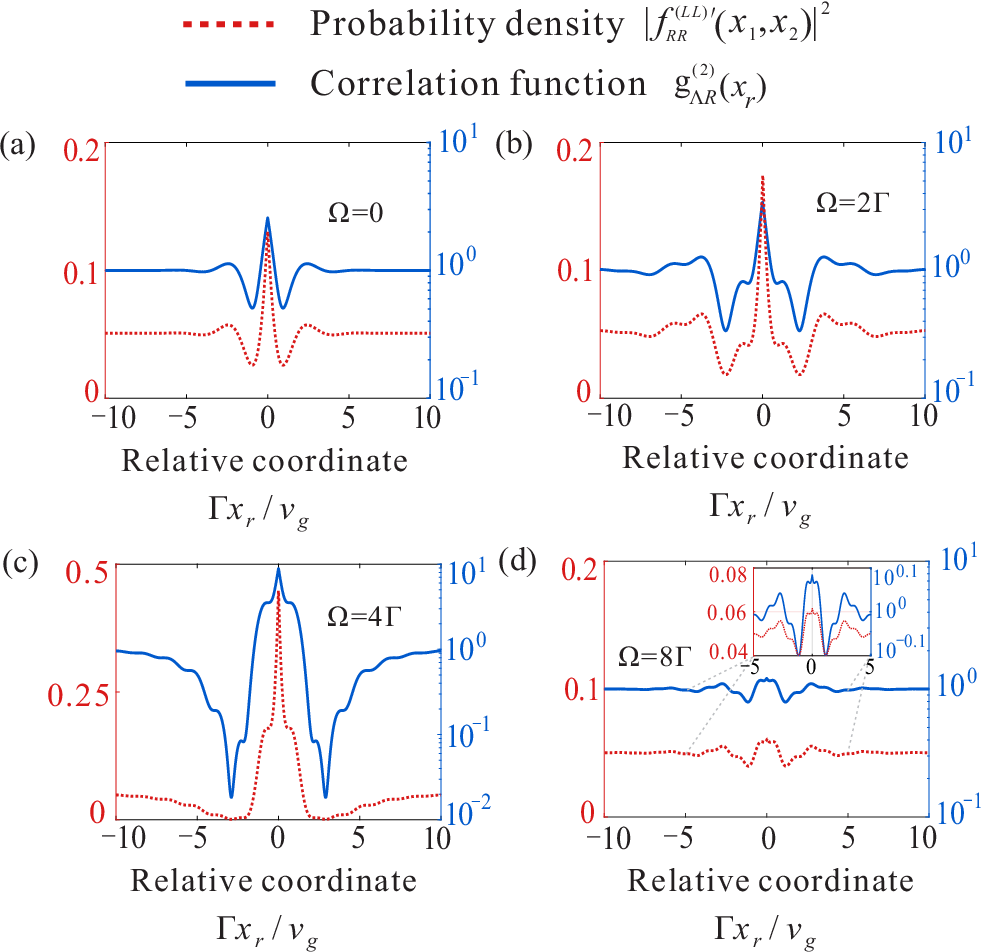}
	\caption{Transmitted two-photon probability density $|f^{(LL)'}_{RR}(x_1,x_2)|^2$ (red dotted curves, left vertical axis) and normalized second-order correlation function $g^{(2)}_{\Lambda R}(x_r)$ (blue solid curves, right vertical axis) as functions of the dimensionless relative coordinate $\Gamma x_r/v_g$, for different values of driving strength $\Omega$. We assume $\Omega=0$ for panel (a), $\Omega=2\Gamma$ for panel (b), $\Omega=4\Gamma$ for panel (c), and $\Omega=8\Gamma$ for panel (d). The inset in panel (d) provides an enlarged view of the oscillatory behavior around $x_r=0$. The other parameters are $\theta=\pi/2$, $k_r=0$, $\delta E=2\Gamma$, and $v_g=1$.}
	\label{fig5}
\end{figure}

We then consider two photons incident from the left side of the waveguide with the same energy but detuned from the $\ket{g} \leftrightarrow \ket{e}$ transition. Figure~\ref{fig5} (red dotted curves, left vertical axis) shows the transmitted two-photon probability density $|f^{(LL)'}_{RR}(x_1,x_2)|^2$ for $k_r = 0$ and $\delta E = 2\Gamma$ at different driving strengths $\Omega$. We see that the coherent drive can greatly reshape the spatial profile of the transmitted two-photon wave function. Compared with the undriven case $\Omega = 0$ [\figpanel{fig5}{a}], a finite driving strength introduces additional spatial structures, including multiple peaks and dips, as shown in Figs.~\figpanelNoPrefix{fig5}{b}--\figpanelNoPrefix{fig5}{d}. These features originate from the dressed-state splitting induced by the coherent drive and the resulting interference among different two-photon scattering pathways. For a stronger drive, e.g., $\Omega = 8\Gamma$, the transmitted two-photon probability density exhibits damped spatial oscillations, as shown in \figpanel{fig5}{d}. The spatial oscillations arise from the interference between the two dressed-state terms in \eqref{tpb} and from their interference with the coherent-scattering term in \eqref{fRRLLprime}.

Similarly, the normalized second-order correlation functions for the two-photon outputs on the right and left sides of the waveguide are, respectively, given by~\cite{fang2014one}
\begin{equation}
	g^{(2)}_{\Lambda R}(x_r) = \mleft| \cos(k_rx_r) - \frac{B'_{k_1k_2}(x_1,x_2)}{t_L(k_1)t_L(k_2)} \mright|^2 ,
\end{equation}
and
\begin{equation}
	g^{(2)}_{\Lambda L}(x_r) = \mleft| \cos(k_rx_r) \mright|^2 ,
\end{equation} 
where we have added the subscript $\Lambda$ to distinguish the results from those of the two-level GA in Eqs.~(\ref{g2r})--(\ref{g2l}).
For $k_1 = k_2$, $g^{(2)}_{\Lambda L}(x_r) = 1$, indicating that the transmitted photons (from right to left) exhibit no spatial bunching or antibunching. In contrast, for photons transmitted from left to right, pronounced spatial correlations can be observed owing to the bound-state contribution.

Figure~\ref{fig5} shows the dependence of $g^{(2)}_{\Lambda R}(x_r)$ on the driving strength (blue solid curves, right vertical axis). For all three nonzero driving strengths shown, \eqref{lambda12} gives \(\mathrm{Im}\,\lambda_{1,2}=-\Gamma/2\). The bound-state amplitude thus has a decay length of $2v_g/\Gamma$ in Figs.~\figpanelNoPrefix{fig5}{b}--\figpanelNoPrefix{fig5}{d}, twice the undriven value $v_g/\Gamma$ in \figpanel{fig5}{a}. In particular, for $\Omega=4\Gamma$, $g^{(2)}_{\Lambda R}(x_r)$ exhibits a pronounced dip, corresponding to a strong antibunching, as shown in \figpanel{fig5}{c}. For a stronger drive, $\Omega = 8\Gamma$, the correlation function shows damped spatial oscillations, as shown in \figpanel{fig5}{d}. The real parts of the poles and the coefficients \(A_{1,2}\) in \eqref{tpb} vary with \(\Omega\), changing the frequencies and amplitudes of the spatial oscillations.


\section{Discussion and conclusion}
\label{sec-dis}

Strong photon-photon interactions and directional control of photon transport are essential ingredients for quantum information processing~\cite{le2021experimental}. Working towards this goal, in this article, we investigated how GAs can be harnessed to provide directional correlations in two-photon scattering. 

In contrast to conventional small-atom systems, where chiral atom--field interactions generally rely on spin--momentum locking~\cite{sollner2015deterministic}, GAs provide a programmable route to directional light--matter interactions through interference between spatially separated coupling points~\cite{chen2022nonreciprocal}, without requiring intrinsically chiral waveguide modes. Under the phase-matching condition $\varphi+\theta=\pi$, combining the phase $\varphi$ acquired when propagating from one coupling point to the next and the phase difference $\theta$ between the coupling strengths at the two coupling points, we find that directionality emerges directly in the photon--photon correlations. This directionality occurs without loss outside the waveguide. In both models, such loss is required for the single-photon transmission probabilities to differ between incidence directions.

For one incidence direction, the transmitted two-photon wave function contains a correlated bound-state contribution, whereas for the opposite direction, the photons propagate independently. Consequently, the total transmission can remain reciprocal while the two-photon correlations exhibit pronounced directional asymmetry, providing a manifestation of quantum nonreciprocity beyond the conventional transmission nonreciprocity. The coupling phase difference controls the strength and spatial extent of these correlations in the case of a two-level GA, while an external coherent drive on the additional transition in the case of a $\Lambda$-type three-level GA provides an additional engineering knob through dressed-state formation and interference.

The resulting direction-dependent two-photon correlations may provide a useful resource for few-photon quantum state transfer and distribution~\cite{mahmoodian2020dynamics}. More generally, extending the present setup to a GA coupled to multiple waveguides may enable programmable routing of correlated photon pairs~\cite{chai2026programmable}. Taken together, these results establish GAs as a versatile platform for engineering direction-dependent few-photon transport and quantum correlations.

Superconducting circuits provide a natural and experimentally established platform for realizing the nonlocal correlations discovered in this article. Experimentally, a two-level GA can be readily implemented using the two lowest energy levels of a transmon qubit as an effective two-level system~\cite{kannan2020waveguide}. A $\Lambda$-type three-level structure can also be engineered in superconducting circuits by tuning their transition-matrix elements~\cite{Gu2017}. 
In this article, we considered a giant transmon molecule coupled to a 1D waveguide. In the strong-nonlinearity limit, this system can be described by an effective GA with either a two-level structure or a driven $\Lambda$-type three-level structure.
This model could be implemented in superconducting circuits using two transmons with engineered nonlinear couplings and coherent parametric drives~\cite{blais2021circuit, ye2021engineering, jin2013photon}, but we regard it foremost as a convenient bosonic representation and a computational framework for studying the two-photon scattering, as we discussed in \secref{sea}. Finally, for microwave photons, the normalized second-order correlation function can be experimentally accessed from field-quadrature measurements at the waveguide output~\cite{Eichler2012}.

\begin{acknowledgments}

YL acknowledges support from the Quantum Science and Technology-National Science and Technology Major Project (Grant No.\ 2023ZD0300704), the National Natural Science Foundation of China (Grant Nos.\ 12574387 and 12547103). LD acknowledges financial support by the Knut och Alice Wallenberg Foundation through Grant No.\ 2022.0090. AFK acknowledges support from the Swedish Foundation for Strategic Research (Grant Nos.\ FFL21-0279 and FUS21-0063), the Horizon Europe programme HORIZON-CL4-2022-QUANTUM-01-SGA via the project 101113946 OpenSuperQPlus100, the Norwegian Research Council through the Norwegian Quantum Software Center (NorQSoft, Grant No.\ 361350), and from the Knut and Alice Wallenberg Foundation through the Wallenberg Centre for Quantum Technology (WACQT).

\end{acknowledgments}

\section*{Data availability} The data that support the findings of this article are not publicly available. The data are available from the authors upon reasonable request.


\appendix

\begin{widetext}


\section{Single-photon scattering amplitudes}
\label{appa}

In this appendix, we derive the single-photon scattering amplitudes of the $\Lambda$-type three-level GA system. In the single-excitation subspace, the Hamiltonian of the total system shown in \eqref{h1} can be rewritten as
\begin{align}
	H &= H_{\mathrm{q}} + H_{\mathrm{w}} + H_{\mathrm{int}} , \\
	H_{\mathrm{q}} &= (\omega_0 - i\gamma_e/2) \ketbra{e}{e} + (\omega_0 - \Delta_c) \ketbra{s}{s} + \frac{\Omega}{2} (\ketbra{e}{s} + \mathrm{H.c.}) , \\
	H_{\mathrm{w}} &= -iv_g \int dx c^\dag_R(x) \frac{\partial}{\partial x} c_R(x) + iv_g \int dx c^\dag_L(x) \frac{\partial}{\partial x} c_L(x) , \\
	H_{\mathrm{int}} &= \sum_{\eta=a,b} \int dx \delta(x-x_\eta) g_\eta \mleft[ c^\dag_R(x) + c^\dag_L(x) \mright] \ketbra{g}{e} + \mathrm{H.c.} 
\end{align}
The states $\ket{g}$, $\ket{e}$, and $\ket{s}$ represent, respectively, the ground state, the excited state, and the metastable state of the $\Lambda$-type three-level GA. Furthermore, $\omega_0$ is the transition frequency between the states $\ket{g}$ and $\ket{e}$, $\Delta_c$ is the detuning of the coherent field from the $\ket{s} \leftrightarrow \ket{e}$ transition, and $\Omega$ is the driving strength of the coherent field. The operators $c^\dag_R(x)$ and $c^\dag_L(x)$ are, respectively, the creation operators of the right-moving and left-moving waveguide modes in real space with the group velocity $v_g$. Finally, $g_\eta$ ($\eta=a,b$) is the complex coupling strength at coupling point $x_\eta$, with $g_a = g e^{-i\theta/2}$ and $g_b = g e^{i\theta/2}$. 

In the single-excitation subspace, the eigenstate of the system can be written as
\begin{equation}\label{ega2}
	\ket{\phi(k)}_\alpha = \int dx \mleft[ \phi^\alpha_R(k,x) c^\dag_R(x) + \phi^\alpha_L(k,x) c^\dag_L(x) \mright] \ket{0,g} + u^\alpha_e(k) \ket{0,e} + u^\alpha_s(k) \ket{0,s} ,
\end{equation}
where $\alpha$ ($\alpha = L, R$) represents the photon initially incident from the $\alpha$ side of the waveguide, $\phi^\alpha_R(k,x)$ and $\phi^\alpha_L(k,x)$ are the single-photon wave functions for right- and left-moving photons, respectively, in the waveguide, $u^\alpha_e(k)$ and $u^\alpha_s(k)$ denote the probability amplitudes of the GA in the excited state and metastable state, respectively, and $\ket{0,v}$ ($v \in \{g,e,s\}$) denotes that the waveguide is in the vacuum state and the GA is in the state $\ket{v}$. For incidence from different sides of the waveguide, the single-photon wave functions take the following forms:
\begin{align}
	\phi^L_R(k,x) &= \frac{e^{ikx}}{\sqrt{2\pi}} \mleft\{ \Theta(-d/2-x) + a_L(k) [\Theta(x+d/2) - \Theta(x-d/2)] + t_L(k) \Theta(x-d/2) \mright\} , \label{eqa3} \\
	\phi^L_L(k,x) &= \frac{e^{-ikx}}{\sqrt{2\pi}} \mleft\{ r_L(k) \Theta(-d/2-x) + b_L(k) [\Theta(x+d/2) - \Theta(x-d/2)] \mright\} , \label{eqa4} \\
	\phi^R_R(k,x) &= \frac{e^{ikx}}{\sqrt{2\pi}} \mleft\{ r_R(k) \Theta(x-d/2) + b_R(k) [\Theta(x+d/2) - \Theta(x-d/2)] \mright\} , \label{eqa5} \\
	\phi^R_L(k,x) &= \frac{e^{-ikx}}{\sqrt{2\pi}} \mleft\{ \Theta(x-d/2) + a_R(k) [\Theta(x+d/2) - \Theta(x-d/2)] + t_R(k) \Theta(-d/2-x) \mright\} , \label{a6}
\end{align}
where $\Theta(x)$ is the Heaviside step function with $\Theta(0) = 1/2$. Here, $t_{L(R)}(k)$ and $r_{L(R)}(k)$ are the single-photon transmission and reflection amplitudes in the regions of $x > d/2$ ($x < -d/2$) and $x < -d/2$ ($x > d/2$), respectively. Furthermore, $a_L(k)$ and $b_L(k)$ are the right- and left-moving amplitudes, respectively, for left incidence, whereas $a_R(k)$ and $b_R(k)$ are the left- and right-moving amplitudes, respectively, for right incidence.

The probability amplitudes can be determined by the Schr\"odinger equation $H \ket{\phi(k)}_\alpha = E_k \ket{\phi(k)}_\alpha$, which gives
\begin{align}
	-iv_g \frac{\partial}{\partial x} \phi^\alpha_R(k,x) + \sum_{\eta=a,b} g_\eta \delta(x-x_\eta) u^\alpha_e(k) - E_k \phi^\alpha_R(k,x) &= 0 , \label{sqa5} \\
	iv_g \frac{\partial}{\partial x} \phi^\alpha_L(k,x) + \sum_{\eta=a,b} g_\eta \delta(x-x_\eta) u^\alpha_e(k) - E_k \phi^\alpha_L(k,x) &= 0 , \\
	\sum_{\eta=a,b} \int dx g^*_\eta \delta(x-x_\eta) \mleft[\phi^\alpha_R(k,x) + \phi^\alpha_L(k,x)\mright] - \mleft(\Delta_k + i\frac{\gamma_e}{2}\mright) u^\alpha_e(k) + \frac{\Omega}{2} u^\alpha_s(k) &= 0 , \\
	-(\Delta_k+\Delta_c) u^\alpha_s(k) + \frac{\Omega}{2} u^\alpha_e(k) &= 0 , \label{sqa8}
\end{align}
with $E_k = k v_g$ satisfying the linear dispersion relation~\cite{chen2022nonreciprocal} and $\Delta_k = E_k - \omega_0$ the frequency detuning between the incident photon and the $\ket{g} \leftrightarrow \ket{e}$ transition of the GA. 

Substituting Eqs.~(\ref{eqa3})--(\ref{a6}) into Eqs.~(\ref{sqa5})--(\ref{sqa8}) and setting $\Delta_c=0$, one obtains
%
\begin{align}
	t_\alpha(k) &= \frac{\Delta_k \mleft( \Delta_k + i\frac{\gamma_e}{2} - \Gamma e^{i\varepsilon_\alpha \theta} \sin\varphi \mright) - \frac{\Omega^2}{4}}{\Delta_k \mleft[ \Delta_k + i\frac{\gamma_e}{2} + i\Gamma \mleft( 1 + e^{i\varphi} \cos\theta \mright) \mright] - \frac{\Omega^2}{4}} , \label{ta} \\
	r_\alpha(k) &= - \frac{i\Gamma \Delta_k (\cos\theta + \cos\varphi)}{\Delta_k \mleft[ \Delta_k + i\frac{\gamma_e}{2} + i\Gamma \mleft( 1 + e^{i\varphi} \cos\theta \mright) \mright] - \frac{\Omega^2}{4}} , \label{ra} \\
	u^\alpha_e(k) &= \frac{\sqrt{v_g\Gamma/\pi} \Delta_k \cos \mleft[ \mleft( \varphi - \varepsilon_\alpha \theta \mright)/2 \mright]}{\Delta_k \mleft[ \Delta_k + i\frac{\gamma_e}{2} + i\Gamma \mleft( 1 + e^{i\varphi} \cos\theta \mright) \mright] - \frac{\Omega^2}{4}} , \label{uea} \\
	u^\alpha_s(k) &= \frac{\frac{\Omega}{2} \sqrt{v_g\Gamma/\pi} \cos \mleft[ \mleft( \varphi - \varepsilon_\alpha \theta \mright)/2 \mright]}{\Delta_k \mleft[ \Delta_k + i\frac{\gamma_e}{2} + i\Gamma \mleft( 1 + e^{i\varphi} \cos\theta \mright) \mright] - \frac{\Omega^2}{4}} , \label{usa}
\end{align}
with $\varepsilon_L = 1$ and $\varepsilon_R = -1$. Under the Markovian approximation, the accumulated phase due to the photon propagation between the two coupling points is $\varphi = k_0 d$, where $k_0 = \omega_0 / v_g$ is the resonant wave vector. Furthermore, $\Gamma = 2 g^2 / v_g$ is the total decay rate of the atomic excited state into the waveguide through the $\ket{e} \rightarrow \ket{g}$ transition at each coupling point.


\section{Derivation for Green's functions}
\label{appb}

In this appendix, we follow the procedure of Ref.~\cite{fang2014one} to derive the Green's functions used in the calculation of the two-photon interacting eigenstate. To simplify the calculations, we ignore the external atomic dissipation rate $\gamma_e$ of the GA~\cite{kannan2020waveguide}. We first consider the case where the driving strength $\Omega = 0$. As shown in \secref{sec-two}, the goal is to calculate the functions $G^{\alpha'_1\alpha'_2}_{xb}(x_1,x_2)$ and $G_{bb}$ (to obtain the two-photon eigenstate), which are defined as
\begin{align}
	G^{\alpha'_1\alpha'_2}_{xb}(x_1,x_2) &= \frac{1}{2} \sum_{\alpha_1,\alpha_2} \int dk_1 dk_2 \frac{{}_{\!\alpha'_1\alpha'_2}\langle x_1x_2|\phi(k_1,k_2)\rangle_{\alpha_1\alpha_2} \langle\phi(k_1,k_2)|bb\rangle}{E - k_1 - k_2 + i0^+} , \label{eqb1} \\
	G_{bb} &= \frac{1}{2} \sum_{\alpha_1,\alpha_2} \int dk_1 dk_2 \frac{\langle bb|\phi(k_1,k_2)\rangle_{\alpha_1\alpha_2} \langle\phi(k_1,k_2)|bb\rangle}{E - k_1 - k_2 + i0^+} . \label{eqb2}
\end{align}
The relations are
\begin{align}
	\langle bb|\phi(k_1,k_2)\rangle_{\alpha_1\alpha_2} &= \sqrt{2} u^{\alpha_1}_e(k_1) u^{\alpha_2}_e(k_2) , \label{eqb3} \\
	{}_{\!\alpha'_1\alpha'_2}\langle x_1x_2|\phi(k_1,k_2)\rangle_{\alpha_1\alpha_2} &= \frac{1}{\sqrt{2}} \mleft[ \phi^{\alpha_1}_{\alpha'_1}(k_1,x_1) \phi^{\alpha_2}_{\alpha'_2}(k_2,x_2) + \phi^{\alpha_2}_{\alpha'_1}(k_2,x_1) \phi^{\alpha_1}_{\alpha'_2}(k_1,x_2) \mright] , \label{eqb4}
\end{align}
with $\alpha'_1 = \alpha'_2$, and
\begin{equation}
	{}_{\!\alpha'_1\alpha'_2}\langle x_1x_2|\phi(k_1,k_2)\rangle_{\alpha_1\alpha_2} = \phi^{\alpha_1}_{\alpha'_1}(k_1,x_1) \phi^{\alpha_2}_{\alpha'_2}(k_2,x_2) + \phi^{\alpha_2}_{\alpha'_1}(k_2,x_1) \phi^{\alpha_1}_{\alpha'_2}(k_1,x_2)
\end{equation}
with $\alpha'_1\neq\alpha'_2$.
Here \(\alpha_j\) labels the incidence side of photon \(j\), and \(\alpha'_\ell\) labels the outgoing propagation direction at \(x_\ell\), with \(j,\ell=1,2\). The explicit expressions of $u^{\alpha_j}_e(k_j)$ and $\phi^{\alpha_j}_{\alpha'_\ell}(k_j,x_\ell)$ are given in \appref{appa}. 


\subsection{Two-level system}

We first consider the scenario in which both photons are located on the right side of the GA, i.e., $x_1$ and $x_2$ satisfy the relation $x_1 > d/2$ and $x_2 > d/2$, and $\alpha'_1\alpha'_2 = RR$. By using the relations shown in Eqs.~(\ref{eqb3}) and (\ref{eqb4}), and performing a change of variables in the integral and replacing $dk_1 dk_2 = dp dq$~\cite{shen2007strongly}, $G^{RR}_{xb}(x_1,x_2)$ becomes
\begin{equation}\label{eqb5}
	G^{RR}_{xb}(x_1,x_2) = -\frac{1}{4\pi} \int dp dq \frac{e^{ipx_c} \mleft( e^{iqx_r} + e^{-iqx_r} \mright)}{p - E - i0^+} \times \frac{\mathcal{N}(p,q)}{\mathcal{D}(p,q)} ,
\end{equation}
where we define $p = k_1 + k_2$ and $q = (k_1 - k_2)/2$; $x_c = (x_1 + x_2)/2$ and $x_r = x_2 - x_1$ are the center-of-mass coordinate and the relative coordinate of the two photons, respectively. The denominator term is given by
\begin{equation}
	\begin{aligned}
		\mathcal{D}(p,q) &= \mleft\{ q + \frac{p}{2} - \omega_0 - \Gamma \sin\varphi \cos\theta + i\Gamma (1 + \cos\varphi \cos\theta) \mright\} \mleft\{ q - \frac{p}{2} + \omega_0 + \Gamma \sin\varphi \cos\theta - i\Gamma (1 + \cos\varphi \cos\theta) \mright\} \\
		&\times \mleft\{ q + \frac{p}{2} - \omega_0 - \Gamma \sin\varphi \cos\theta - i\Gamma (1 + \cos\varphi \cos\theta) \mright\} \mleft\{ q - \frac{p}{2} + \omega_0 + \Gamma \sin\varphi \cos\theta + i\Gamma (1 + \cos\varphi \cos\theta) \mright\}
	\end{aligned}
\end{equation}
and the numerator term is
\begin{equation}
	\begin{aligned}
		\mathcal{N}(p,q) &= \mleft\{ i\Gamma (\cos\theta + \cos\varphi) \sqrt{\Gamma/\pi} \cos\frac{\varphi + \theta}{2} - \mleft( \frac{p}{2} + q - \omega_0 - \Gamma e^{i\theta} \sin\varphi \mright) \sqrt{\Gamma/\pi} \cos\frac{\varphi - \theta}{2} \mright\} \\
		&\times \mleft\{ i\Gamma (\cos\theta + \cos\varphi) \sqrt{\Gamma/\pi} \cos\frac{\varphi + \theta}{2} - \mleft( \frac{p}{2} - q - \omega_0 - \Gamma e^{i\theta} \sin\varphi \mright) \sqrt{\Gamma/\pi} \cos\frac{\varphi - \theta}{2} \mright\}.
	\end{aligned}
\end{equation}

By employing the standard contour integral to solve \eqref{eqb5}, we obtain
\begin{equation}
	\begin{aligned}
		G^{RR}_{xb}(x_1,x_2) &= \frac{4\pi g_1(\varphi,\theta) f_1(\varphi,\theta) e^{i E x_c} e^{i \mleft( \frac{E}{2} - \omega_0 \mright) |x_r|} e^{-\Gamma (1 + e^{i\varphi} \cos\theta) |x_r|}}{4i \Gamma (1 + \cos\varphi \cos\theta) \mleft[ E - (z_+ + z_-)/2 \mright] \mleft(E - z_-\mright)} 
		+ \frac{4\pi g_2(\varphi,\theta) f_2(\varphi,\theta) e^{i E x_c} e^{-i \mleft( \frac{E}{2} - \omega_0 \mright) |x_r|} e^{-\Gamma (1 + e^{-i\varphi} \cos\theta) |x_r|}}{4i\Gamma (1 + \cos\varphi \cos\theta) \mleft[ E - (z_+ + z_-)/2 \mright] \mleft( E - z_+ \mright)} \\
		&- \frac{4\pi g^2_2(\varphi,\theta) e^{i E x_c} e^{-i [E - 2\omega_0 - 2i\Gamma (1 + e^{-i\varphi} \cos\theta)] x_c} e^{-i \mleft( \frac{E}{2} - \omega_0 \mright) |x_r|} e^{-\Gamma (1 + e^{-i\varphi} \cos\theta) |x_r|}}{2 \mleft[ 2i\Gamma (1 + \cos\varphi \cos\theta) \mright]^2 \mleft( E - z_+ \mright)}
	\end{aligned}
\end{equation}
with
\begin{align}
	g_1(\varphi,\theta) &= i\Gamma (\cos\theta + \cos\varphi) \sqrt{\Gamma/\pi} \cos\frac{\varphi + \theta}{2} + i\Gamma [1 + \cos(\varphi - \theta)] \sqrt{\Gamma/\pi} \cos\frac{\varphi - \theta}{2} , \\
	g_2(\varphi,\theta) &= i\Gamma (\cos\theta + \cos\varphi) \sqrt{\Gamma/\pi} \cos\frac{\varphi + \theta}{2} - i\Gamma [1 + \cos(\varphi + \theta)] \sqrt{\Gamma/\pi} \cos\frac{\varphi - \theta}{2} , \\
	f_1(\varphi,\theta) &= i\Gamma (\cos\theta + \cos\varphi) \sqrt{\Gamma/\pi} \cos\frac{\varphi + \theta}{2} - \mleft\{ E - 2\omega_0 - 2\Gamma \cos\theta \sin\varphi + i\Gamma [1 + \cos(\varphi + \theta)] \mright\} \sqrt{\Gamma/\pi} \cos\frac{\varphi-\theta}{2} , \\
	f_2(\varphi,\theta) &= i\Gamma (\cos\theta + \cos\varphi) \sqrt{\Gamma/\pi} \cos\frac{\varphi + \theta}{2} - \mleft\{ E - 2\omega_0 - 2\Gamma \cos\theta \sin\varphi - i\Gamma [1 + \cos(\varphi - \theta)] \mright\} \sqrt{\Gamma/\pi} \cos\frac{\varphi-\theta}{2} ,\\
    z_\pm &= 2\omega_0 + 2\Gamma \sin\varphi \cos\theta \pm 2i\Gamma (1 + \cos\varphi \cos\theta).
\end{align}
$G^{LR}_{xb}(x_1,x_2)$ and $G^{LL}_{xb}(x_1,x_2)$ can be obtained similarly, with
\begin{equation}
	\begin{aligned}
	G^{LR}_{xb}(x_1,x_2) & =\frac{2\sqrt{2}\pi \mleft[ g_1(\varphi,-\theta) f_1(\varphi,\theta) + g_1(\varphi,\theta) f_1(\varphi,-\theta) \mright] e^{i E x_r/2} e^{2i \mleft( \frac{E}{2} - \omega_0 \mright) |x_c|} e^{-2\Gamma (1 + e^{i\varphi} \cos\theta) |x_c|}}{4i\Gamma (1 + \cos\varphi \cos\theta) \mleft[ E - (z_+ + z_-)/2 \mright] \mleft( E - z_- \mright)} \\
	&+ \frac{2\sqrt{2}\pi \mleft[ g_2(\varphi,-\theta) f_2(\varphi,\theta) + g_2(\varphi,\theta) f_2(\varphi,-\theta) \mright] e^{i E x_r/2} e^{-2i \mleft( \frac{E}{2} - \omega_0 \mright) |x_c|} e^{-2\Gamma (1 + e^{-i\varphi} \cos\theta) |x_c|}}{4i\Gamma (1 + \cos\varphi \cos\theta) \mleft[ E - (z_+ + z_-)/2 \mright] \mleft( E - z_+ \mright)} \\
	&- \frac{2\sqrt{2}\pi g_2(\varphi,\theta) g_2(\varphi,-\theta) e^{i E x_r/2} e^{-i \mleft[ E - 2\omega_0 - 2i\Gamma (1 + e^{-i\varphi} \cos\theta) \mright] x_r/2} e^{-2i \mleft( \frac{E}{2} - \omega_0 \mright) |x_c|} e^{-2\Gamma (1 + e^{-i\varphi} \cos\theta) |x_c|}}{2 \mleft[ 2i\Gamma (1 + \cos\varphi \cos\theta) \mright]^2 \mleft( E - z_+ \mright)}, 
	\end{aligned}
\end{equation}
and
\begin{equation}
	\begin{aligned}
		G^{LL}_{xb}(x_1,x_2) &= \frac{4\pi g_1(\varphi,-\theta) f_1(\varphi,-\theta)e^{-iEx_c} e^{i \mleft( \frac{E}{2} - \omega_0 \mright) |x_r|} e^{-\Gamma (1 + e^{i\varphi} \cos\theta) |x_r|}}{4i\Gamma (1 + \cos\varphi \cos\theta) \mleft[ E - (z_+ + z_-)/2\mright] \mleft[ E - z_- \mright]} 
		+ \frac{4\pi g_2(\varphi,-\theta) f_2(\varphi,-\theta) e^{-i E x_c} e^{-i \mleft( \frac{E}{2} - \omega_0 \mright) |x_r|} e^{-\Gamma (1 + e^{-i\varphi} \cos\theta) |x_r|}}{4i\Gamma (1 + \cos\varphi \cos\theta) \mleft[ E - (z_+ + z_-)/2 \mright] \mleft( E - z_+ \mright)} \\
		&- \frac{4\pi g^2_2(\varphi,-\theta) e^{-i E x_c} e^{-i \mleft[ E - 2\omega_0 - 2i\Gamma (1 + e^{-i\varphi} \cos\theta) \mright] x_c} e^{-i \mleft( \frac{E}{2} - \omega_0 \mright) |x_r|} e^{-\Gamma (1 + e^{-i\varphi} \cos\theta) |x_r|}}{2 \mleft[ 2i\Gamma (1 + \cos\varphi \cos\theta) \mright]^2 \mleft( E - z_+ \mright)} . 
	\end{aligned}
\end{equation}
The \(LL\) expression follows from the \(RR\) expression by substituting \((x_1,x_2,\theta)\mapsto(-x_1,-x_2,-\theta)\). Using the relation shown in \eqref{eqb3} and the same contour-integral method as above, we similarly obtain the expression of $G_{bb}$:
\begin{equation}
	G_{bb} = \frac{1}{E - 2\omega_0 + 2i\Gamma (1 + e^{i\varphi} \cos\theta)}.
\end{equation}
%


\subsection{Three-level system with drive}

Next, we calculate the Green's functions in the case of the driving strength $\Omega \neq 0$, which we use to obtain the two-photon interacting eigenstate in the case of the three-level $\Lambda$-type GA coupled to a waveguide. As we mentioned in \secref{sec-ex}, there are three two-excitation states in this situation: $\ket{1} = \mleft( b^\dag_e \mright)^2 \ket{0}_{\mathrm{sys}} / \sqrt{2}$, $\ket{2} = b^\dag_e b^\dag_s \ket{0}_{\mathrm{sys}}$, and $\ket{3} = \mleft( b^\dag_s \mright)^2 \ket{0}_{\mathrm{sys}} / \sqrt{2}$. To simplify the calculations, we consider the specific case in which the coupling phase difference $\theta$ and accumulated phase $\varphi$ satisfy the relation $\theta + \varphi = \pi$~\cite{chen2022nonreciprocal}. The Green's functions can be written as
\begin{align}
	G^{\alpha'_1\alpha'_2}_m(x_1,x_2) &= {}_{\!\alpha'_1\alpha'_2}\langle x_1x_2|G_0(E)|m\rangle = \frac{1}{2} \sum_{\alpha_1,\alpha_2} \int dk_1 dk_2 \frac{{}_{\!\alpha'_1\alpha'_2}\langle x_1x_2|\phi(k_1,k_2)\rangle_{\alpha_1\alpha_2} \langle\phi(k_1,k_2)|m\rangle}{E - k_1 - k_2 + i0^+} , \label{G3xb13} \\
	G_{mn} &= \langle m|G_0(E)|n\rangle = \frac{1}{2} \sum_{\alpha_1,\alpha_2} \int dk_1 dk_2 \frac{\langle m|\phi(k_1,k_2)\rangle_{\alpha_1\alpha_2} \langle\phi(k_1,k_2)|n\rangle}{E - k_1 - k_2 + i0^+} , \label{G3db14}
\end{align}
with the relations
\begin{align}
	\bra{1}\phi(k_1,k_2)\rangle_{\alpha_1\alpha_2} &= \sqrt{2} u^{\alpha_1}_e(k_1) u^{\alpha_2}_e(k_2) , \label{trb15} \\
	\bra{2}\phi(k_1,k_2)\rangle_{\alpha_1\alpha_2} &= u^{\alpha_1}_e(k_1) u^{\alpha_2}_s(k_2) + u^{\alpha_2}_e(k_2) u^{\alpha_1}_s(k_1) , \\
    \langle3|\phi(k_1,k_2)\rangle_{\alpha_1\alpha_2} &= \sqrt{2} u^{\alpha_1}_s(k_1) u^{\alpha_2}_s(k_2) . \label{trb15-3}
\end{align}

Assuming that two photons are incident from the left side of the waveguide and scattered to the right side of the waveguide, the Green's function in \eqref{G3xb13} can be rewritten as
\begin{equation}\label{G3R}
	G^{RR}_m(x_1,x_2) = \frac{1}{2} \sum_{\alpha_1,\alpha_2} \int dk_1 dk_2 \frac{{}_{\!RR}\langle x_1x_2|\phi(k_1,k_2)\rangle_{\alpha_1\alpha_2} \langle\phi(k_1,k_2)|m\rangle}{E - k_1 - k_2 + i0^+}, \quad m = 1,2,3 .
\end{equation}
Here, we explicitly write down the calculation process of $G^{RR}_1(x_1,x_2)$ as an example. According to Eqs.~(\ref{trb15})--(\ref{trb15-3}) and (\ref{eqb4}), $G^{RR}_1(x_1,x_2)$ becomes
\begin{equation}
	G^{RR}_1(x_1,x_2) = -\frac{1}{4\pi} \int dp dq \frac{e^{i p x_c} \mleft( e^{i q x_r} + e^{-i q x_r} \mright)}{p - E - i0^+} \times \frac{\mathcal{N}^\Lambda_{1R}(p,q)}{\mathcal{D}^\Lambda_{1R}(p,q)} .
\end{equation}
The numerator term of $G^{RR}_1(x_1,x_2)$ has the form
\begin{equation}
	\mathcal{N}^\Lambda_{1R}(p,q) = \frac{\Gamma}{\pi} \mleft( \frac{p}{2} + q -\omega_0 \mright) \mleft( \frac{p}{2} - q -\omega_0 \mright) \sin^2\theta ,
\end{equation}
and the denominator term is written as
\begin{equation}
	\mathcal{D}^\Lambda_{1R}(p,q) = \mleft( q + \frac{p}{2} - \omega_0 - \lambda_1 \mright) \mleft( q + \frac{p}{2} - \omega_0 - \lambda_2 \mright) \mleft( q - \frac{p}{2} + \omega_0 + \lambda_1 \mright) \mleft( q - \frac{p}{2} + \omega_0 + \lambda_2 \mright)
\end{equation}
with
\begin{equation}
    \lambda_{1/2} = \frac{1}{2} \mleft( \Gamma e^{-i\theta} \sin\theta \pm \sqrt{\Omega^2 + \Gamma^2 e^{-2i\theta} \sin^2\theta} \mright) , \\
\end{equation}

In the following, we use the standard contour integral to evaluate the integral involving variables $q$ and $p$. After some calculations, we obtain
\begin{equation}
	G^{RR}_1(x_1,x_2) = \frac{2\Gamma \sin^2\theta \mleft(2\delta E - \lambda_1 \mright) \lambda_1}{f_1(\lambda_1,\lambda_2)} e^{i E x_c} e^{i (\delta E - \lambda_1) |x_r|} + \lambda_1 \leftrightarrow \lambda_2
\end{equation}
with
\begin{equation}
	f_1(\lambda_1,\lambda_2) = 2 (\lambda_2 - \lambda_1) (\delta E - \lambda_1) (2\delta E - \lambda_1 - \lambda_2) .
\end{equation}
The notation $\lambda_1 \leftrightarrow \lambda_2$ denotes the exchange operation that swaps $\lambda_1$ and $\lambda_2$ (and also $\lambda^*_1 \leftrightarrow \lambda^*_2$ if complex conjugates appear), e.g., for any expression $F(\lambda_1,\lambda_2)$, we have
\begin{equation}
	F(\lambda_1,\lambda_2) + \lambda_1 \leftrightarrow \lambda_2 = F(\lambda_1,\lambda_2) + F(\lambda_2,\lambda_1) .
\end{equation}
The same procedure gives the other two kernels, which are obtained as
\begin{align}
	G^{RR}_2(x_1,x_2) &= \frac{\sqrt{2} \delta E \Omega \Gamma \sin^2\theta}{f_1(\lambda_1,\lambda_2)} e^{i E x_c} e^{i (\delta E - \lambda_1) |x_r|} + \lambda_1 \leftrightarrow \lambda_2 , \\
	G^{RR}_3(x_1,x_2) &= \frac{\Omega^2 \Gamma \sin^2\theta}{2f_1(\lambda_1,\lambda_2)} e^{i E x_c} e^{i (\delta E - \lambda_1) |x_r|} + \lambda_1 \leftrightarrow \lambda_2 .
\end{align}

We next give a detailed derivation for \eqref{G3db14}. Taking $G_{11}$ as an example, its numerator and denominator are respectively described as
\begin{equation}
	\mathcal{N}^\Lambda_{11}(p,q) = \mleft( \Gamma / \pi \mright)^2 \mleft( \frac{p}{2} + q - \omega_0 \mright)^2 \mleft( \frac{p}{2} - q - \omega_0 \mright)^2 \sin^4\theta 
\end{equation}
and
\begin{equation}
\begin{aligned}
\mathcal{D}^\Lambda_{11}(p,q) &= \mleft( q + \frac{p}{2} - \omega_0 - \lambda_1 \mright) \mleft( q + \frac{p}{2} - \omega_0 - \lambda_2 \mright) \mleft( q - \frac{p}{2} + \omega_0 + \lambda_1 \mright) \mleft( q - \frac{p}{2} + \omega_0 + \lambda_2 \mright) \\
&\times \mleft( q + \frac{p}{2} - \omega_0 - \lambda^*_1 \mright) \mleft( q + \frac{p}{2} - \omega_0 - \lambda^*_2 \mright) \mleft( q - \frac{p}{2} + \omega_0 + \lambda^*_1 \mright) \mleft( q - \frac{p}{2} + \omega_0 + \lambda^*_2 \mright) .
\end{aligned}
\end{equation}
Then $G_{11}$ has the form
\begin{equation}
	G_{11} = - \int dp dq \frac{1}{p - E - i0^+} \times \frac{\mathcal{N}^\Lambda_{11}(p,q)}{\mathcal{D}^\Lambda_{11}(p,q)} .
\end{equation}
Following the procedure used above, we have
\begin{equation}
	G_{11} = \frac{4\Gamma^2 \sin^4\theta}{\mleft( \lambda_1 - \lambda_2 \mright)^2} \mleft[ \frac{\lambda^4_1}{\mleft( 2\lambda_1 + 2\omega_0 - E \mright) \mleft( \lambda_1 - \lambda^*_1 \mright)^2 \mleft( \lambda_1 - \lambda^*_2 \mright)^2} - \frac{\lambda^2_1 \lambda^2_2}{\mleft( E - 2\omega_0 - \lambda_1 - \lambda_2 \mright) \mleft( \lambda_1 - \lambda^*_1 \mright) \mleft( \lambda_2 - \lambda^*_2 \mright) \mleft| \mleft( \lambda_1 - \lambda^*_2 \mright) \mright|^2} + \lambda_1 \leftrightarrow \lambda_2 \mright].
\end{equation}

The other $G_{mn}$ can be obtained using a similar method, with the detailed expressions given as follows:
\begin{align}
		G_{12} &= \frac{\sqrt{2} \Omega \Gamma^2 \sin^4\theta}{\mleft( \lambda_1 - \lambda_2 \mright)^2} \mleft[ \frac{2\lambda_1^3}{\mleft( 2\lambda_1 + 2\omega_0 - E \mright) \mleft( \lambda_1 - \lambda^*_1 \mright)^2 \mleft( \lambda_1 - \lambda^*_2 \mright)^2} - \frac{\lambda_1 \lambda_2 \mleft( \lambda_1 + \lambda_2 \mright)}{\mleft( E - 2\omega_0 - \lambda_1 - \lambda_2 \mright) \mleft( \lambda_1 - \lambda^*_1 \mright) \mleft( \lambda_2 - \lambda^*_2 \mright) \mleft| \mleft( \lambda_1 - \lambda^*_2 \mright) \mright|^2} + \lambda_1 \leftrightarrow \lambda_2 \mright] , \\
		G_{13} &= \frac{\Omega^2 \Gamma^2 \sin^4\theta}{\mleft( \lambda_1 - \lambda_2 \mright)^2} \mleft[ \frac{\lambda_1^2}{\mleft( 2\lambda_1 + 2\omega_0 - E \mright) \mleft( \lambda_1 - \lambda^*_1 \mright)^2 \mleft( \lambda_1 - \lambda^*_2 \mright)^2} - \frac{\lambda_1 \lambda_2}{\mleft( E - 2\omega_0 - \lambda_1 - \lambda_2 \mright) \mleft( \lambda_1 - \lambda^*_1 \mright) \mleft( \lambda_2 - \lambda^*_2 \mright) \mleft| \mleft( \lambda_1 - \lambda^*_2 \mright) \mright|^2} + \lambda_1 \leftrightarrow \lambda_2 \mright] , \\
		G_{22} &= \frac{\Omega^2 \Gamma^2 \sin^4\theta}{2\mleft( \lambda_1 - \lambda_2 \mright)^2} \mleft[ \frac{4\lambda_1^2}{\mleft( 2\lambda_1 + 2\omega_0 - E \mright) \mleft( \lambda_1 - \lambda^*_1 \mright)^2 \mleft( \lambda_1 - \lambda^*_2 \mright)^2} - \frac{\mleft( \lambda_1 + \lambda_2 \mright)^2}{\mleft( E - 2\omega_0 - \lambda_1 - \lambda_2 \mright) \mleft( \lambda_1 - \lambda^*_1 \mright) \mleft( \lambda_2 - \lambda^*_2 \mright) \mleft| \mleft( \lambda_1 - \lambda^*_2 \mright) \mright|^2} + \lambda_1 \leftrightarrow \lambda_2 \mright] , \\
		G_{23} &= \frac{\sqrt{2} \Omega^3 \Gamma^2 \sin^4\theta}{4\mleft( \lambda_1 - \lambda_2 \mright)^2} \mleft[ \frac{2\lambda_1}{\mleft( 2\lambda_1 + 2\omega_0 - E \mright) \mleft( \lambda_1 - \lambda^*_1 \mright)^2 \mleft( \lambda_1 - \lambda^*_2 \mright)^2} - \frac{\mleft( \lambda_1 + \lambda_2 \mright)}{\mleft( E - 2\omega_0 - \lambda_1 - \lambda_2 \mright) \mleft( \lambda_1 - \lambda^*_1 \mright) \mleft( \lambda_2 - \lambda^*_2 \mright) \mleft| \mleft( \lambda_1 - \lambda^*_2 \mright) \mright|^2} + \lambda_1 \leftrightarrow \lambda_2 \mright] , \\
		G_{33} &= \frac{\Omega^4 \Gamma^2 \sin^4\theta}{4\mleft( \lambda_1 - \lambda_2 \mright)^2} \mleft[ \frac{1}{\mleft( 2\lambda_1 + 2\omega_0 - E \mright) \mleft( \lambda_1 - \lambda^*_1 \mright)^2 \mleft( \lambda_1 - \lambda^*_2 \mright)^2} - \frac{1}{\mleft( E - 2\omega_0 - \lambda_1 - \lambda_2 \mright) \mleft( \lambda_1 - \lambda^*_1 \mright) \mleft( \lambda_2 - \lambda^*_2 \mright) \mleft| \mleft( \lambda_1 - \lambda^*_2 \mright) \mright|^2} + \lambda_1 \leftrightarrow \lambda_2 \mright] , \\
	    G_{21} &= G_{12}, \quad G_{31} = G_{13}, \quad G_{32} = G_{23} .
\end{align}
The pole expressions above are written for distinct poles and \(\Omega\ne0\). When the poles coincide, the terms related by \(\lambda_1\leftrightarrow\lambda_2\) are combined before taking the limit. For \(\Omega=0\), the \(s\) mode decouples and the scattering amplitudes are given by the two-level calculation. 


\section{$\delta$-Normalization for two-photon scattering state}
\label{appc}

In this appendix, we summarize the properties of the two-photon interacting eigenstate in the case of directional transmission. The asymptotic two-photon output state can be written as
\begin{equation}
	\ket{\psi_{\rm out}(k_1,k_2)}_{LL} = \int dx_1 dx_2 \frac{f^{(LL)}_{RR}(x_1,x_2)}{\sqrt{2}} c^\dag_R(x_1) c^\dag_R(x_2) \ket{0}
\end{equation}
with
\begin{equation}
	f^{(LL)}_{RR}(x_1,x_2) = \frac{\sqrt{2} e^{i E x_c}}{2\pi} \mleft[ \cos(k_r x_r) t_L(k_1) t_L(k_2) - B_{k_1k_2}(x_1,x_2) \mright]
	= \frac{\sqrt{2} e^{i E x_c}}{2\pi} \mleft[ \cos(k_r x_r) \frac{(s^*)^2 + k_r^2}{s^2 + k_r^2} - \frac{g^2_e}{s^2 + k_r^2} e^{-s |x_r|} \mright] ,
\end{equation}
where $s = \Gamma(1 - e^{-i\theta} \cos\theta) - i(E/2 - \omega_0)$, $g_e = 2\Gamma \sin^2\theta$, $k_r = (k_1 - k_2)/2$ is half of the energy difference between two photons, $E = k_1 + k_2$ denotes the total energy of the two photons, and $x_c = (x_1 + x_2)/2$ and $x_r = x_2 - x_1$ are the center-of-mass coordinate and the relative coordinate of the two photons, respectively. The normalization and orthogonality relations of the output states are given by
\begin{equation}\label{b2}
	\begin{aligned}
	{}_{\!LL}\langle\psi_{\rm out}(k^{\prime}_1,k^{\prime}_2)|\psi_{\rm out}(k_1,k_2)\rangle_{LL} &= \frac{1}{2\pi^2} \int \int dx_c dx_r e^{i(E - E^{\prime}) x_c} \mleft[ A^{\prime} \cos(k^{\prime}_r x_r) - \frac{g^2_e}{s^{*2} + k_r^{\prime2}} e^{-s^* |x_r|} \mright] \mleft[ A \cos(k_r x_r) - \frac{g^2_e}{s^2 + k_r^2} e^{-s |x_r|} \mright] \\
	&= \delta(k_1 - k^{\prime}_1) \delta(k_2 - k^{\prime}_2) + \delta(k_1 - k^{\prime}_2) \delta(k_2 - k^{\prime}_1)
	\end{aligned}
\end{equation}
with $A = (s^{*2} + k_r^2) / (s^2 + k_r^2)$, $A^{\prime} = (s^2 + k_r^{\prime2}) / (s^{*2} + k_r^{\prime 2})$, and $k^{\prime}_r
= (k^{\prime}_1 - k^{\prime}_2) / 2$. The first term on the right-hand side of \eqref{b2} is called the direct term, and the second term is called the exchange term~\cite{shen2007strongly}.


\end{widetext}

\bibliography{ref}

\end{document}